\documentclass[twocolumn,journal]{IEEEtran}
\usepackage{amsmath,amssymb,amsfonts,amsthm,mathtools}
\usepackage{cite,graphicx,booktabs,array,microtype}
\usepackage[caption=false,font=footnotesize]{subfig}
\usepackage{stfloats}
\usepackage[hidelinks]{hyperref}
\newtheorem{theorem}{Theorem}
\newtheorem{lemma}{Lemma}
\newtheorem{proposition}{Proposition}
\newtheorem{corollary}{Corollary}
\theoremstyle{definition}
\newtheorem{remark}{Remark}
\newtheorem{example}{Example}
\newcommand{\E}{\mathbb{E}}
\newcommand{\PP}{\mathbb{P}}
\newcommand{\Eo}{\mathbb{E}^{0}}
\newcommand{\Po}{\mathbb{P}^{0}}
\newcommand{\ind}{\mathbf{1}}
\newcommand{\dd}{\,\mathrm{d}}
\newcommand{\ii}{\mathrm{intra}}
\newcommand{\ee}{\mathrm{inter}}
\newcommand{\pc}{p_{\mathrm{cov}}}
\newcommand{\pct}{\widetilde p_{\mathrm{cov}}}
\DeclareMathOperator{\Var}{Var}
\DeclareMathOperator{\SINR}{SINR}
\DeclareMathOperator{\Poisson}{Poisson}
\DeclareMathOperator{\GammaDist}{Gamma}

\begin{document}
\title{User-Centric Interference Nulling in LEO Satellite Networks:\ An Orbit-Aware Analysis}
\author{Chang-Sik Choi,~\emph{Member,~IEEE}\thanks{This work was funded partly by NRF RS-2024-00334240 and BK21 FOUR(Connected AI Education \& Research Program for Industry and Society Innovation, KAIST EE, No. 4120200113769).}\thanks{The author is with the School of Electrical Engineering, Korea Advanced Institute of Science and Technology (KAIST), Daejeon, Republic of Korea (e-mail: changsik@kaist.ac.kr).}}
\maketitle

\begin{abstract}
In dense low Earth orbit (LEO) satellite networks, each user receives strong interference from many nearby cochannel satellites. In downlink user-centric interference nulling, the user asks these satellites to place spatial nulls toward it, but each null consumes an antenna dimension of the satellite's own transmission. We ask how far a user should send requests and how the orbital structure changes this choice. We model the satellites by a spherical Cox point process with random orbits, and each satellite accepts a bounded number of requests. We derive the intra-orbit and inter-orbit request loads at a satellite. Intra-orbit requests dominate at small angles, and an inter-orbit request is never more likely to be accepted than an intra-orbit one at the same distance. From these loads, we approximate the signal-to-interference-plus-noise ratio (SINR) coverage and mean spectral efficiency. Nulling reduces spectral efficiency with few antennas, whereas more antennas open a useful range of request angles. Cox models fitted to Starlink positions select nearly the same best request angle as simulations on these positions. Hence, request angles and null budgets should depend on the number of antennas and the number of satellites per orbit, not on the satellite density alone.
\end{abstract}
\begin{IEEEkeywords}
LEO satellite networks, interference nulling, coordinated beamforming, Cox point process, Palm distribution, SINR coverage.
\end{IEEEkeywords}

\section{Introduction}
\label{sec:intro}
Dense low Earth orbit (LEO) constellations can support many simultaneous links only by reusing limited frequency resources across satellites~\cite{9502642,3gpp_ntn}. Satellites visible from overlapping ground regions can then interfere with one another's users. Increasing the satellite population consequently raises an interference-management question alongside the question of service availability. Spatial interference nulling offers a way to protect neighboring users while retaining simultaneous transmissions on the same resource~\cite{5594708,6410048,cui2016usercentric,kim2024coordinated}. Its value depends on whether the interference removed compensates for the antenna dimensions diverted from each satellite's own transmission~\cite{hunter2008transmission,huang2013net_ase}.

This balance is a network problem even when each transmitter constructs its beam locally. A user may request protection from several interferers, and each interferer may receive requests from several users. With finitely many antennas, a transmitter cannot guarantee every requested null while retaining its desired transmission. It must limit the number of accepted nulls~\cite{cui2016usercentric}. Enlarging the region from which a user requests protection therefore has two effects: it reaches additional interferers and creates more competition for their spatial resources. The serving satellite faces the same competing requests from neighboring users. An analysis of the resulting signal-to-interference-plus-noise ratio (SINR) must account for interference protection and desired-signal loss under a rule that all transmitters can follow simultaneously.

Orbital structure is particularly important in satellite networks because it affects competition for nulls. The same satellite population can be distributed over a few densely populated orbits or many sparsely populated orbits. These configurations can place different numbers of interferers and requesting users near a scheduled link, despite having the same mean satellite density. The orbital configuration can thus affect both the interference requiring suppression and the availability of nulls to suppress it. Understanding this dependence is necessary to choose a useful request range and null budget, rather than infer their performance from satellite density alone.

\subsection{Related Work}
Stochastic geometry provides spatially averaged SINR coverage and rate expressions that reveal the effects of network density, propagation, and resource allocation~\cite{baccelli2009stochastic,andrews2011tractable,haenggi2012sg}. For satellite networks, spherical binomial point process (BPP) models retain a fixed population and support serving-distance and downlink analysis~\cite{okati2020downlink,talgat2020nearest,talgat2021sgleo}. Poisson point process (PPP) models simplify visibility and interference calculations~\cite{alhourani2021analytic}, and nonhomogeneous intensities incorporate geographic density variation~\cite{9681887}. These models establish useful analytical reference cases. However, because they place satellites independently, these models do not identify which satellites share an orbit. Consequently, matching a spatial intensity does not determine the joint populations of neighboring regions. These joint populations matter when users in overlapping regions request nulls from the same transmitters.

Cox models based on random geometric supports retain the roads or orbits on which transmitters are located. In vehicular networks, Poisson-line Cox models place transmitters on random roads and account for the supporting line of a typical transmitter~\cite{chetlur2018coverage,chetlur2018success}. For LEO satellite networks, a spherical construction that generates orbits first and then places satellites along them was introduced in~\cite{choi2024cox}. Extensions accommodate multiple altitudes and heterogeneous LEO networks~\cite{choi2024multialti,choi2024hetleo}. The same geometric approach also supports analyses of delay-tolerant data harvesting and aerial-platform-assisted downlinks~\cite{10436110,10771991}. Together, these studies show why mean satellite density alone is insufficient for assessing deployment choices: adding orbits need not have the same effect as adding satellites to existing orbits. These analyses, however, concern the distances and coverage of a single serving link. None of them describes how many neighboring users compete for the antenna resources of one transmitter. Under finite-capacity nulling, this competition decides which users are protected. The remaining question is therefore how the orbital configuration affects the requests received and the protection granted at each transmitter.

Answering this question first requires specifying the cooperation mechanism. Joint transmission strengthens a desired link through multiple transmitters~\cite{6909064,6928420}. Spherical PPP analyses characterize cooperative coverage~\cite{shang2023cooperative}, cell-free massive MIMO~\cite{li2026cellfree}, and clustered satellite service~\cite{lee2025clustered}. In contrast, interference nulling protects neighboring users while each satellite keeps serving its own user with the same antennas~\cite{5594708,bjornson2013optcluster}. Its benefit must therefore be weighed against the desired-signal cost at the protecting transmitter.

Spatial analyses of nulling account for the finite antenna resources through random coordination clusters with antenna and feedback constraints~\cite{6410048} and user-centric policies with bounded request acceptance~\cite{cui2016usercentric}. For LEO downlinks, dynamic coordinated-beamforming analysis uses Poisson point processes to model satellite and user locations on concentric spheres~\cite{kim2024coordinated}. Downlink precoding for LEO satellites from statistical channel information, which does not require instantaneous channel feedback, was developed in~\cite{you2020massive}. Orbital structure adds a further dependence to this resource-allocation problem. The same neighboring satellites generate interference, and their users send requests to both the serving satellite and its interferers. The SINR analysis must therefore retain the joint request loads at these satellites, not only an average acceptance probability.

The practical objective is to determine how broadly users should request protection and how many antenna dimensions transmitters should devote to those requests. A useful policy must improve the performance of simultaneously served links after accounting for the desired-signal cost. Because orbital grouping changes both request competition and interference, a policy chosen from the mean satellite density alone need not remain beneficial across constellations that differ in the numbers of orbits and satellites per orbit. This leads to our central question: \emph{When does interference nulling benefit a satellite network?}

To answer this question, we analyze interference protection and desired-signal loss under a common nulling protocol in the spherical Cox model. We evaluate their balance through SINR coverage and mean spectral efficiency as functions of the numbers of orbits and satellites per orbit, the number of antennas, and the null budget.

\subsection{Contributions}
Our contributions are as follows.
\begin{itemize}
\item \textbf{Model of orbital request competition.} We model user-centric nulling in the spherical Cox network under a common protocol with a bounded null budget at every satellite. We distinguish requests from users served by satellites on the recipient's orbit from requests associated with other orbits. Each accepted request protects a neighboring user but removes an antenna dimension from the satellite's own transmission.
\item \textbf{Request loads, acceptance probabilities, and SINR.} We derive the joint distribution of intra-orbit and inter-orbit request loads and the exact acceptance probabilities under random and nearest-first selection. Intra-orbit requests dominate small caps because their mean grows linearly with the request angle, whereas the inter-orbit mean grows quadratically. We quantify the intra-orbit share and excess dispersion of the load. At the same distance, an inter-orbit request is never more likely to be accepted than an intra-orbit request. We derive the joint loads at a serving satellite and an interferer to obtain serving-load-conditioned SINR coverage and mean spectral-efficiency approximations. These approximations preserve the covariance between desired power and interference. The mean received powers also provide a simple criterion for selecting the request angle without a coverage computation.
\item \textbf{Design insights.} At equal mean satellite population, fewer, denser orbits increase the need for protection while reducing its availability. A nulling policy must therefore account for the number of cochannel satellites per orbit. Our comparisons show that orbit-free models give useful rate approximations when each orbit carries few cochannel satellites. The best request angle grows with the number of antennas. The request angle and null budget should therefore be chosen according to the antenna resources and orbital configuration. Under nadir pairing, users can implement the request angle as a received-power threshold. With sufficient antennas, nulls formed from user positions retain a useful request range under the tested line-of-sight-dominated channels. On Starlink positions, the fitted Cox models select nearly the same best request angle as simulations on those positions.
\end{itemize}

\subsection{Organization}
Section~\ref{sec:model} defines the network and nulling protocol. Sections~\ref{sec:load} and~\ref{sec:acceptance} derive the request loads, acceptance probabilities, and mean powers. Section~\ref{sec:sinr} develops the SINR approximations and the channel extension. Section~\ref{sec:numerical} evaluates their accuracy and the design choices. Section~\ref{sec:conclusion} concludes the paper.

\section{System Model and Interference Nulling}
\label{sec:model}
\subsection{Orbital Geometry and Scheduled Users}
We consider concentric Earth and satellite spheres with radii $R_e$ and $R_s=R_e+h$, where $h>0$ is the altitude. In the isotropic Cox model~\cite{choi2024cox}, the satellites lie on a Poisson number of orbits with mean $\lambda>0$. Each orbit is a great circle of the satellite sphere whose plane passes through the Earth center with an independent isotropic orientation. On each orbit, an independent homogeneous Poisson process places $\mu>0$ satellites on average. We denote the satellite process by $\Psi$ and retain orbital identities. Its mean population is $n=\lambda\mu$.

Let $\mathcal O$ be the random set of orbits. It is a Poisson process on the great circles of the satellite sphere with intensity measure $\lambda\rho$, where $\rho$ is the isotropic probability measure. Conditional on $\mathcal O$, the satellite process is Poisson with the random intensity measure
\begin{equation}
 \Lambda_{\mathcal O}(\mathbb S)=\frac{\mu}{2\pi R_s}\sum_{o\in\mathcal O}\operatorname{length}(\mathbb S\cap o)
 \label{eq:cox-intensity}
\end{equation}
for a region $\mathbb S$ of the satellite sphere, where the length is measured along each orbit. Because $\Psi$ is conditionally Poisson with random intensity measure $\Lambda_{\mathcal O}$, it is a Cox process. Counts in disjoint regions are independent conditional on $\mathcal O$, but shared orbits introduce dependence. Note that a PPP or BPP with the same mean population lacks this orbital dependence.

Each satellite $x\in\Psi$ serves one scheduled user at its nadir $u_x=(R_e/R_s)x$. All satellites use one time--frequency resource, and each serves its user with a steerable beam, as in dedicated narrow-beam service. This nadir pairing specifies the scheduled users without a nearest-satellite association rule. It also expresses the number of requests received by a satellite as a count of satellites. We later extend the analysis to several users per satellite in Remark~\ref{rem:multiuser} and relax the nadir pairing in Section~\ref{sec:displacement}.

We analyze a typical scheduled user, namely the nadir user of a typical satellite. Its performance is averaged under the Palm probability $\Po$ of $\Psi$, with expectation $\Eo[\cdot]$ and variance $\Var^0$~\cite{baccelli2009stochastic,haenggi2012sg}. By rotational invariance, we place the typical serving satellite $x_0$ at the north pole of the satellite sphere. Its user $u_0=u_{x_0}$ has the serving distance $h$. Let $\theta_x=\angle(x,x_0)$ be the geocentric angular separation of an interferer from $x_0$. Its distance to $u_0$ is $D(\theta_x)=\sqrt{h^2+2R_eR_s(1-\cos\theta_x)}$. With the geometric horizon as the visibility boundary, the interferer is visible when $\theta_x\leq\phi_v=\arccos(R_e/R_s)<\pi/2$.

\subsection{Requests and Capacity-Limited Acceptance}
\label{sec:protocol}
In this paper, we fix a request angle $0\leq\phi\leq\phi_v$ within which null requests are received. Every scheduled user $u_y$ requests interference nulling from each other satellite $x$ for which $\angle(x,y)\leq\phi$. We call the spherical cap of angular radius $\phi$ around $y$ the request cap of $u_y$. This angular-cap rule selects a random number of interferers in each constellation. The number of requests received by satellite $x$ is $R_x=\sum_{y\in\Psi\setminus\{x\}}\ind\{\angle(x,y)\leq\phi\}$, where $\ind\{\cdot\}$ denotes the indicator function. The nadir correspondence makes the request relation reciprocal. Thus, $R_x$ also equals the number of requests issued by $u_x$ in each realization. Note that this reciprocity concerns only requests and does not guarantee their subsequent acceptance.

\begin{figure}[!t]
\centering
\includegraphics[width=\columnwidth]{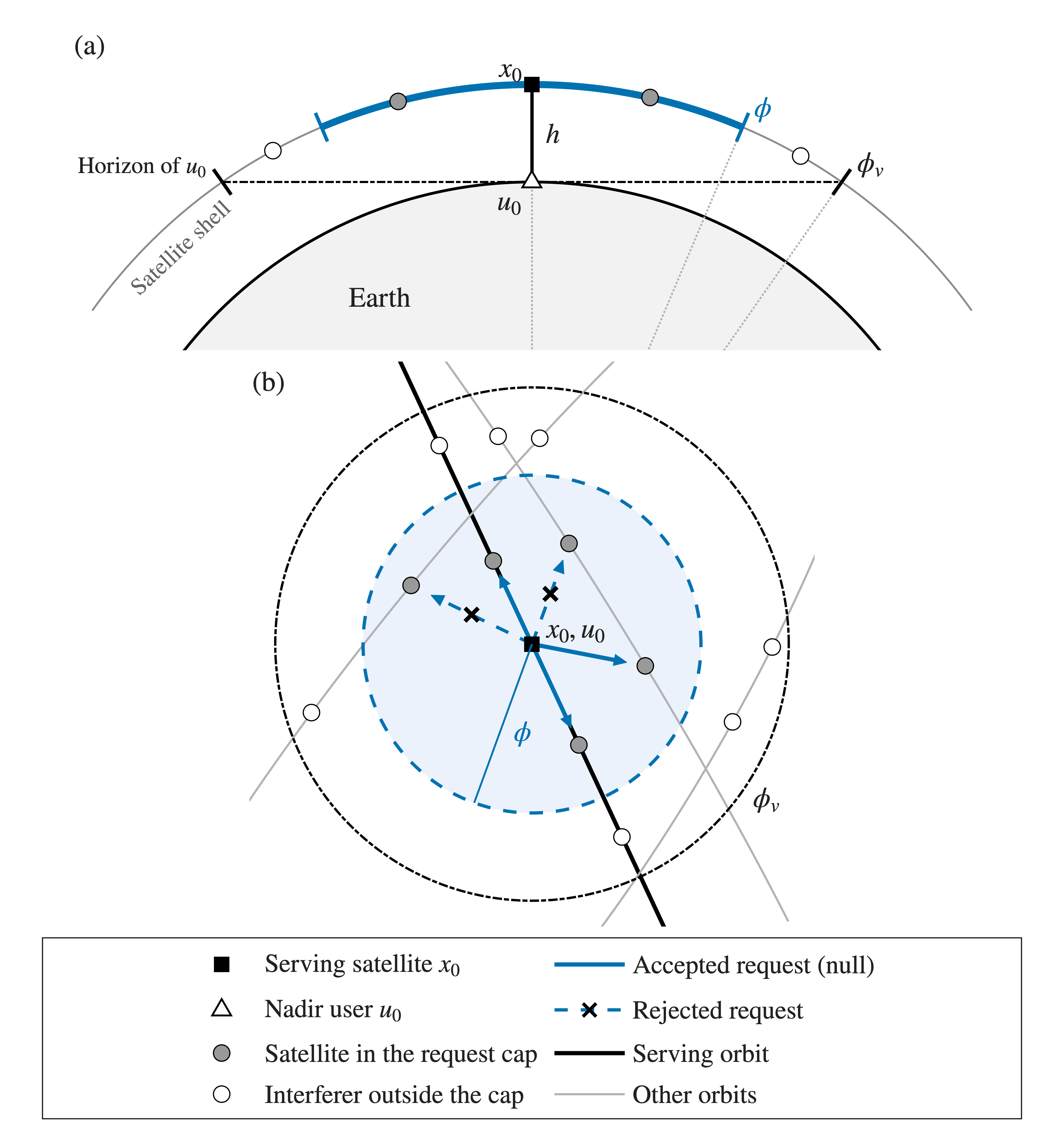}
\caption{Network geometry and nulling protocol, with the altitude in (a) exaggerated. (a) Cross-section through the serving satellite $x_0$ and its nadir user $u_0$. The user requests nulls from the satellites within the request angle $\phi$ around $x_0$, and the satellites within the angle $\phi_v$ are visible above its horizon. (b) View from above $x_0$. Each satellite accepts at most $L$ of the requests that it receives from all users, so some requests of $u_0$ are rejected. Satellites between $\phi$ and $\phi_v$ interfere without requests.}
\label{fig:schematic}
\end{figure}

Every satellite has $M\geq2$ transmit antennas. We fix a maximum number of nulls $L\in\{0,\ldots,M-1\}$, called the null budget. Satellite $x$ accepts $A_x=\min(L,R_x)$ requests. If $R_x>L$, it selects a uniformly random subset of size $L$. Conditional on the complete satellite geometry, different satellites select their subsets independently. The selection uses \emph{geometry}, not instantaneous channel gains. Let $\mathcal A_x$ be the set of users whose requests satellite $x$ accepts. An interferer that rejects a request continues to interfere with that user. For the typical serving satellite, we write $R_0=R_{x_0}$ and $A_0=A_{x_0}$. Fig.~\ref{fig:schematic} illustrates the protocol.

\subsection{Channel Model and Beam Construction}
\label{sec:beam}
Let $\mathbf h_{x,u}\in\mathbb C^M$ be the small-scale channel from satellite $x$ to user $u$. We model the channels as $\mathcal{CN}(\mathbf0,\mathbf I_M)$ vectors that are independent across links and of the geometry and request selections~\cite{martinez2023phase}. Here $\mathbf I_M$ is the $M\times M$ identity matrix. We assume that each transmitter has perfect channel state information (CSI) for its desired and accepted users~\cite{ahmad2023hybrid,li2026cellfree}. We use this full-rank Rayleigh benchmark to isolate finite spatial resources from orbital request geometry. We later extend the analysis to line-of-sight channels in Section~\ref{sec:channel} and evaluate nulls formed from user positions in Section~\ref{sec:num-channel}.

We form the matrix $\mathbf H_x$ whose columns are the channels to the users in $\mathcal A_x$. For $A_x>0$, define
\begin{align}
 \mathbf\Pi_x&=\mathbf I_M-
 \mathbf H_x(\mathbf H_x^{*}\mathbf H_x)^{-1}\mathbf H_x^{*},
 \label{eq:projector}\\
 \mathbf w_x&=\frac{\mathbf\Pi_x\mathbf h_{x,u_x}}
 {\|\mathbf\Pi_x\mathbf h_{x,u_x}\|}.
 \label{eq:beam}
\end{align}
Here $*$ denotes conjugate transpose. For $A_x=0$, set $\mathbf\Pi_x=\mathbf I_M$, giving maximum-ratio transmission. All beams have unit norm, and every satellite transmits with fixed total power $P_{\rm tx}$. Each satellite sends its own user's data using local CSI, without coherent joint transmission.

\begin{lemma}[Projection beamforming~{\cite[Sec.~III]{cui2016usercentric}}]
\label{lem:beam}
Under the channel and selection assumptions above, all beams in~\eqref{eq:beam} exist simultaneously with probability one. Conditional on $A_x=a$, the desired power gain $G_x=|\mathbf h_{x,u_x}^{*}\mathbf w_x|^2$ is $\GammaDist(M-a,1)$. For an accepted user the interference gain is zero. For an unaccepted user distinct from $u_x$, its interference gain has the exponential distribution with mean one.
\end{lemma}
\begin{IEEEproof}
Conditional on $a\leq M-1$ accepted users, their independent Gaussian channels have rank $a$ almost surely. The desired channel is independent of the remaining $(M-a)$-dimensional subspace. Its projection is nonzero almost surely, and its squared norm has the distribution $\GammaDist(M-a,1)$, as in~\cite[Sec.~III]{cui2016usercentric}. Each accepted channel is orthogonal to the resulting beam. An unaccepted channel is independent of this unit vector. The squared magnitude of its inner product with the beam is therefore unit-mean exponential. Since the total satellite population is finite almost surely, the beam-existence statement holds simultaneously at every transmitter.
\end{IEEEproof}

\subsection{Received Powers and Performance Metrics} 
Let $\alpha>0$ be the path-loss exponent and $\ell_h$ the large-scale channel power gain at the serving distance $h$. The gain from a satellite at separation $\theta$ to $u_0$ is given by $\ell_h\ell(\theta)$, where $\ell(\theta)=(h/D(\theta))^\alpha$ and $\ell(0)=1$. We divide all powers by $p_h=P_{\rm tx}\ell_h$. The desired power is then $G_0=G_{x_0}$, and the receiver noise power $\sigma^2>0$ becomes $\nu=\sigma^2/p_h$.

Let $B_x=\ind\{u_0\in\mathcal A_x\}$. Conditional on the geometry and acceptance decisions, the typical user's interference and SINR are
\begin{align}
 I&=\sum_{\substack{x\in\Psi\setminus\{x_0\}\\\theta_x\leq\phi_v}}
          (1-B_x)H_x\ell(\theta_x),
 \label{eq:interference}\\
 \SINR&=\frac{G_0}{I+\nu},\qquad
 G_0\mid A_0\sim\GammaDist(M-A_0,1),
 \label{eq:sinr}
\end{align}
where the $H_x$ are independent unit-mean exponential variables for this receiver by Lemma~\ref{lem:beam}. 

We evaluate the SINR coverage probability $\pc(\tau)=\Po(\SINR>\tau)$ for $\tau\geq0$ and the mean spectral efficiency $\mathcal R=\Eo[\log_2(1+\SINR)]$ of the typical user, which we also call the rate. Both metrics include desired-signal loss from nulling, but not time or bandwidth for channel acquisition and message delivery. We later count these messages in Section~\ref{sec:accounting}. The request angle that maximizes $\mathcal R$ is referred to as the best request angle, and the request angles at which nulling increases $\mathcal R$ over no nulling are referred to as the useful request range. Table~\ref{tab:parameters} summarizes the notation and the default values of the numerical evaluation in Section~\ref{sec:numerical}.

\begin{table}[t]
\caption{Notation and default values}
\label{tab:parameters}
\centering\footnotesize
\begin{tabular}{@{}>{\raggedright\arraybackslash}p{0.16\columnwidth}>{\raggedright\arraybackslash}p{0.46\columnwidth}>{\raggedright\arraybackslash}p{0.28\columnwidth}@{}}
\toprule
Symbol & Description & Default value\\
\midrule
$R_e$, $h$ & Earth radius and altitude & $6371$, $550$ km\\
$\lambda$, $\mu$ & Mean number of orbits and mean number of satellites per orbit & $(20,60)$, $(60,20)$, $(120,10)$\\
$n=\lambda\mu$ & Mean satellite population & $1200$\\
$x_0$, $u_0$ & Typical serving satellite and its nadir user & --\\
$\theta_x$ & Geocentric angle between $x$ and $x_0$ & --\\
\addlinespace[3pt]
$\phi$, $\phi_v$ & Request angle and largest visible angle & --\\
$b$ & Mean cap population at an independent location & $0$--$40$\\
$a_\phi$ & Mean number of intra-orbit requests & --\\
$M$ & Transmit antennas per satellite & $8$--$32$\\
$L$ & Maximum number of accepted requests & $6$; also $3,16,24$ for $M=32$\\
$R_0$, $A_0$ & Requests received and accepted by $x_0$ & --\\
$q_{\ii}$, $q_{\ee}(\theta)$ & Acceptance probabilities of intra- and inter-orbit requests & --\\
\addlinespace[3pt]
$\ell(\theta)$ & Normalized path gain $(h/D(\theta))^\alpha$ & --\\
$\alpha$ & Path-loss exponent & $2.2$\\
$\nu$ & Normalized receiver noise & $0.08$\\
$K$ & Rician factor & $0$, $10$, $20$ dB\\
$G_0$, $I$ & Normalized desired power and interference & --\\
$\tau$ & SINR threshold & $-10$ to $20$ dB\\
$\mathcal R$ & Mean spectral efficiency & --\\
$\Phi$ & Ratio of the mean desired power to the mean interference plus noise & --\\
\bottomrule
\end{tabular}
\end{table}

\section{Request Load and Antenna Dimensions}
\label{sec:load}
\subsection{Palm Geometry and Cap Population}
The number of requests contributed by an orbit depends on the length of its arc inside the request cap. We call the minimum angular separation $t$ of an orbit from a cap center its offset. The intersected half-angle of the orbit is $\omega_\phi(t)=\arccos(\cos\phi/\cos t)$ for $0\leq t\leq\phi$ and $\omega_\phi(t)=0$ for $t>\phi$. The intersected angular length is $2\omega_\phi(t)$. For an isotropically oriented orbit, the absolute inner product of the unit normal of its plane with the cap-center direction is uniform on $[0,1]$ and equals $\sin t$. Changing variables gives the offset density $\cos t$ on $[0,\pi/2]$, so the orbit offsets form a Poisson process with intensity measure $\lambda\cos t\dd t$.

\begin{lemma}[Palm decomposition of the Cox model~{\cite{choi2024cox,baccelli2009stochastic}}]
\label{lem:palm}
Under the reduced Palm distribution at $x_0$, the other satellites consist of an independent copy of the original Cox process and an independent Poisson process of mean population $\mu$ on an additional isotropic orbit through $x_0$. The latter orbit is the serving satellite's orbit, which we call the serving orbit.
\end{lemma}
\begin{IEEEproof}
Applying the Campbell formula first to the orbits and then to the satellites on each orbit gives the result~\cite{choi2024cox}.
\end{IEEEproof}

Let $R=R_{x_0}$ and split it into intra-orbit and inter-orbit requests, $R=R_{\ii}+R_{\ee}$. Two convenient geometric quantities are
\begin{equation}
 b=\frac{n}{2}(1-\cos\phi),\qquad
 a_\phi=\frac{\mu\phi}{\pi}.
 \label{eq:b-a}
\end{equation}
The independently centered cap has mean population $b$. This parameter specifies the request angle, not an actual request count. The term $a_\phi$ is the mean request number from the serving orbit.

\begin{theorem}[Request-load distribution]
\label{thm:load}
The intra-orbit and inter-orbit request numbers are independent under $\Po$. Their joint probability generating function is
\begin{align}
 G(z_i,z_e)
 &=\exp\{a_\phi(z_i-1)\}\notag\\
 &\quad\times\exp\left\{\lambda\int_0^\phi
 \left[e^{\frac{\mu}{\pi}\omega_\phi(t)(z_e-1)}-1\right]
 \cos t\dd t\right\}.
 \label{eq:load-joint-pgf}
\end{align}
In particular, $G_R(z)=G(z,z)$ is the probability generating function of $R$, and
\begin{align}
 \Eo[R]&=b+a_\phi,
 \label{eq:load-mean}\\
 \Var^0(R)&=b+a_\phi+
 \frac{\lambda\mu^2}{\pi^2}
 \int_0^\phi\omega_\phi(t)^2\cos t\dd t.
 \label{eq:load-var}
\end{align}
If $Z(\phi)$ is the number of unordered same-orbit satellite pairs in an independently centered cap, then
\begin{equation}
 \Var^0(R)-\Eo[R]=2\E[Z(\phi)].
 \label{eq:pair-variance}
\end{equation}
\end{theorem}
\begin{IEEEproof}
By Lemma~\ref{lem:palm}, the serving orbit and the rest of the Cox process are independent. The serving orbit intersects the request cap in an interval of angular length $2\phi$. Its satellites form a Poisson process along the orbit with intensity $\mu/(2\pi)$ per radian of arc, so $R_{\ii}$ is Poisson with mean $a_\phi$.

An orbit at offset $t\leq\phi$ contributes a Poisson number with mean $\mu\omega_\phi(t)/\pi$. Given the orbits, these numbers are independent, so the generating function of $R_{\ee}$ is the product of their factors $e^{(\mu/\pi)\omega_\phi(t)(z_e-1)}$. The orbit offsets form a Poisson process with intensity $\lambda\cos t\dd t$, so averaging this product gives the second factor in~\eqref{eq:load-joint-pgf}. Since $R_{\ii}$ is independent of $R_{\ee}$, its generating function $e^{a_\phi(z_i-1)}$ is the first factor.

Differentiating $\log G_R(z)$ at $z=1$ gives the mean and the second factorial cumulant. The original Cox contribution has mean $b$ because its intensity is uniform and the cap occupies a fraction $(1-\cos\phi)/2$ of the sphere. Equivalently,
\begin{equation}
 \frac{\lambda\mu}{\pi}\int_0^\phi
        \omega_\phi(t)\cos t\dd t=b.
 \label{eq:cap-identity}
\end{equation}
The first derivative is therefore $b+a_\phi$. The second derivative is the last term in~\eqref{eq:load-var}. Adding the mean converts the second factorial cumulant to the variance.

Finally, a Poisson count of mean $v$ has an expected $v^2/2$ unordered pairs. We apply this identity to each orbit that intersects an independently centered cap and then average over the orbital process. As a result, we obtain \eqref{eq:pair-variance}.
\end{IEEEproof}

Conditioning on a satellite retains its serving orbit, which contributes $a_\phi=\mu\phi/\pi$ additional neighbors in~\eqref{eq:load-mean}. The ordinary random orbits create the excess variance in~\eqref{eq:load-var} through the factor $\lambda\mu^2$. At fixed mean population $n=\lambda\mu$, both effects increase with the mean number of satellites per orbit $\mu$. In contrast, conditioning on a satellite in a PPP adds no serving orbit and creates no excess variance. Similarly, the BPP only retains the global fixed-population constraint.

\begin{corollary}[Small caps and orbit-free reference models]
\label{cor:scaling}
For fixed $\lambda$ and $\mu$, $\Eo[R]=\mu\phi/\pi+n\phi^2/4+O(\phi^4)$ as $\phi\downarrow0$. We measure excess dispersion by $\Var^0(R)/\Eo[R]-1$, which is zero for a Poisson load. The intra-orbit share of the mean load and the excess dispersion of the load satisfy
\begin{align}
 f_{\ii}(\phi)&:=\frac{\Eo[R_{\ii}]}{\Eo[R]}
   =\frac{1}{1+\pi\lambda(1-\cos\phi)/(2\phi)},
 \label{eq:intra-share}\\
 \frac{\Var^0(R)}{\Eo[R]}-1&=\frac{8}{3\pi^2}\,\mu\phi\,
   \bigl[1-f_{\ii}(\phi)\bigr]\bigl(1+O(\phi^2)\bigr).
 \label{eq:dispersion}
\end{align}
For fixed $n$ and $\phi$, letting $\lambda\to\infty$ and $\mu=n/\lambda$ gives $R\Rightarrow\Poisson(b)$. A homogeneous spherical Poisson model with mean population $n$ has this Poisson request distribution exactly. For a spherical binomial model with a fixed population $N$, the reduced Palm request number instead satisfies $R_{\rm BPP}\sim\operatorname{Binomial}(N-1,(1-\cos\phi)/2)$.
\end{corollary}
\begin{IEEEproof}
Substituting $1-\cos\phi=\phi^2/2+O(\phi^4)$ into~\eqref{eq:load-mean} gives the expression of $\Eo[R]$. The share~\eqref{eq:intra-share} is the ratio of $a_\phi$ to $b+a_\phi$ after division by $a_\phi$.

For~\eqref{eq:dispersion}, the identity $\cos\omega_\phi(t)=\cos\phi/\cos t$ gives $\omega_\phi(t)^2=\phi^2-t^2+O(\phi^4)$. The integral in~\eqref{eq:load-var} is therefore $2\phi^3/3+O(\phi^5)$. Dividing the excess term by $b+a_\phi=(\mu\phi/\pi)(1+\pi\lambda\phi/4)(1+O(\phi^2))$ gives $(2\lambda\mu\phi^2/(3\pi))/(1+\pi\lambda\phi/4)$. This expression equals the right side of~\eqref{eq:dispersion} because $1-f_{\ii}=(\pi\lambda\phi/4)/(1+\pi\lambda\phi/4)$ up to the same relative error.

With $\mu=n/\lambda$, the inner exponential in~\eqref{eq:load-joint-pgf} has first-order term $b(z-1)$ after integration over $t$ by~\eqref{eq:cap-identity}. Higher terms vanish as $\lambda\mu^2=n^2/\lambda\to0$, while $a_\phi\to0$. Thus $G_R(z)\to e^{b(z-1)}$. Slivnyak's theorem for the spherical PPP gives this distribution directly. Under the reduced Palm distribution of the binomial model, the other $N-1$ satellites are independent and uniform, each entering the cap with probability $(1-\cos\phi)/2$.
\end{IEEEproof}

For small caps, the linear term $\mu\phi/\pi$ dominates the quadratic term $n\phi^2/4$. To first order in $\phi$, the indices~\eqref{eq:intra-share} and~\eqref{eq:dispersion} depend on two dimensionless numbers. The number $\lambda\phi$ is proportional to the mean number of orbits crossing the cap, and $\mu\phi$ is proportional to the mean number of satellites on one crossing orbit. A small $\lambda\phi$ lets the serving orbit carry a major share of the load, and a large $\mu\phi$ makes the load overdispersed. Both indices vanish in the PPP limit, where $\mu\to0$ at fixed $n$. Section~\ref{sec:geometry-benchmarks} later uses them to locate where the Cox and PPP predictions differ. To determine how the request load affects acceptance, we use its full distribution because the accepted number saturates at the null budget.

\subsection{Accepted Requests and Remaining Dimensions}
Let $p_r=\Po(R=r)$, the coefficient of $z^r$ in $G_R(z)$. The accepted number $A=\min(L,R)$ has distribution
\begin{equation}
 \Po(A=a)=
 \begin{cases}
 p_a,&0\leq a<L,\\
 1-\sum_{r=0}^{L-1}p_r,&a=L.
 \end{cases}
 \label{eq:A-pmf}
\end{equation}
For $L=0$, this distribution is concentrated at zero.

\begin{corollary}[Fraction of accepted requests]
\label{cor:global-pg}
The expected number of accepted requests is $\Eo[A]=L-\sum_{r=0}^{L-1}(L-r)p_r$. For $\phi>0$, the fraction of the accepted requests is $p_g^{\rm req}=\Eo[A]/(b+a_\phi)$.
\end{corollary}
\begin{IEEEproof}
Taking the expectation in~\eqref{eq:A-pmf} gives $\Eo[A]$. The Campbell formula gives $n\Eo[R]$ requests and $n\Eo[A]$ accepted requests on average, and thus $p_g^{\rm req}$ is given by their ratio. Note that issued and received totals agree in every realization because each request has one source and one recipient.
\end{IEEEproof}

\section{Acceptance, Signaling, and Mean Powers}
\label{sec:acceptance}
Section~\ref{sec:load} counted the accepted requests, but the reduction of interference depends on which links they protect. This section derives the acceptance probability of a requested link by its orbital type and separation. It then uses this probability for the signaling by orbital type and for the mean received powers, which give a rule for the request angle.

\subsection{Two-Point Palm Acceptance Probabilities}
\label{sec:nearest}
For recipient load $j\geq1$, random selection accepts a specified request with probability $f_L(j)=\min(L,j)/j$. We denote by $q_{\ii}$ and $q_{\ee}(\theta)$ the intra-orbit and inter-orbit acceptance probabilities under the corresponding two-point Palm distributions at the requester and the recipient. Here $0<\theta\leq\phi$ is the pair separation, with values at zero defined by continuity.

\begin{theorem}[Type- and distance-conditioned acceptance]
\label{thm:acceptance}
Suppose $0<\phi\leq\phi_v$. Let $R'$ have the request-load distribution of Theorem~\ref{thm:load}, with probability generating function $G_R$. 

For an intra-orbit request, $q_{\ii}=\E[f_L(1+R')]$. For an inter-orbit request, let $\beta$ be uniform on $[0,\pi]$ and independent of $R'$, and define
\begin{align}
 \delta(\theta,\beta)&=\arcsin(\sin\theta\,|\sin\beta|),
 \label{eq:delta}\\
 J_{\theta,\beta}\mid\beta&\sim\Poisson
   \left(\frac{\mu}{\pi}\omega_\phi(\delta(\theta,\beta))\right),
 \label{eq:J-extra}
\end{align}
independently of $R'$ conditional on $\beta$. Then
\begin{equation}
 q_{\ee}(\theta)=\E[f_L(1+R'+J_{\theta,\beta})]
       \leq q_{\ii}.
 \label{eq:qout}
\end{equation}
Moreover, $q_{\ee}(\theta)$ is nondecreasing for $0\leq\theta\leq\phi$.
\end{theorem}
\begin{IEEEproof}
For an intra-orbit pair, the requester contributes one request. By Slivnyak's theorem, the other satellites on their shared orbit still form a Poisson process with the same intensity. The other orbits form an independent copy of the original Cox process by Lemma~\ref{lem:palm}. The remaining load therefore has distribution $R'$, independent of separation inside the cap, proving the intra-orbit statement.

For an inter-orbit pair, conditioning on the requester adds its orbit. The recipient's orbit and the original Cox process contribute $R'$. The requester contributes one, and its other orbital neighbors contribute $J_{\theta,\beta}$.

The requester's orbit has a uniform orientation $\beta\in[0,\pi]$. The absolute inner product of the unit normal of its plane with the recipient direction is $\sin\theta|\sin\beta|$, giving offset~\eqref{eq:delta}. The cap-intersection length $2\omega_\phi(\delta)$ gives~\eqref{eq:J-extra}. Random selection at the resulting total load gives~\eqref{eq:qout}.

Since $f_L$ is nonincreasing and $J_{\theta,\beta}\geq0$, adding this term cannot increase acceptance. This proves the inequality. Finally, $\theta\leq\phi<\pi/2$ implies that $\delta(\theta,\beta)$ is nondecreasing in $\theta$. The intersected orbit interval and its Poisson mean therefore decrease with $\theta$. A monotone Poisson coupling makes $J_{\theta,\beta}$ nonincreasing. Applying the nonincreasing function $f_L$ proves that $q_{\ee}(\theta)$ is nondecreasing.
\end{IEEEproof}

The additional orbit in~\eqref{eq:J-extra} makes inter-orbit acceptance depend on $\mu$, even at fixed $n$. Increasing separation reduces the orbit's intersection with the recipient's cap, explaining the increased acceptance toward the boundary. A PPP or BPP has no requesting orbit to insert.

Random selection treats all requesters alike and needs no ranking, so it serves as the baseline of the protocol. A satellite can instead accept its closest requesters. Under nadir pairing, a requester at separation $\theta$ receives mean interference power $\ell(\theta)$ from the recipient, so this nearest-first selection protects the requesters that receive the strongest interference. It changes which requests are accepted but not how many, so $A_x=\min(L,R_x)$ still holds for this case.

\begin{proposition}[Nearest-first selection]
\label{prop:nearest}
Under nearest-first selection, a request at separation $0<\theta\leq\phi$ is accepted with probabilities
\begin{align}
 q^{\rm nf}_{\ii}(\theta)&=\PP\bigl(R'_\theta\leq L-1\bigr),
 \label{eq:nf-intra}\\
 q^{\rm nf}_{\ee}(\theta)&=\PP\bigl(R'_\theta+J'_{\theta,\beta}\leq L-1\bigr),
 \label{eq:nf-inter}
\end{align}
where $R'_\theta$ has the generating function of Theorem~\ref{thm:load} with request angle $\theta$, $\beta$ is uniform on $[0,\pi]$, and $J'_{\theta,\beta}\mid\beta\sim\Poisson(\mu\omega_\theta(\delta(\theta,\beta))/\pi)$ independently of $R'_\theta$. Both probabilities are nonincreasing in $\theta$. Moreover, $q^{\rm nf}_{\ee}(\theta)\leq q^{\rm nf}_{\ii}(\theta)$.
\end{proposition}
\begin{IEEEproof}
A request at separation $\theta$ is accepted if and only if at most $L-1$ other requesters lie within angle $\theta$ of the recipient, and all of them lie in its cap because $\theta\leq\phi$. For an intra-orbit pair, the shared orbit contributes a Poisson number of such satellites with mean $\mu\theta/\pi$, and the other orbits keep their distribution. The count therefore has the generating function of Theorem~\ref{thm:load} with $\phi$ replaced by $\theta$, which gives~\eqref{eq:nf-intra}. For an inter-orbit pair, the requester's orbit has offset $\delta(\theta,\beta)$ as in Theorem~\ref{thm:acceptance}, and its other satellites within angle $\theta$ of the recipient add $J'_{\theta,\beta}$, which gives~\eqref{eq:nf-inter}.

The caps of angle $\theta$ are nested, so $R'_\theta$ is nondecreasing in $\theta$ stochastically. In the meantime, the ratio $\cos\theta/\cos\delta=\sqrt{(1-\sin^2\theta)/(1-\sin^2\beta\,\sin^2\theta)}$ decreases in $\theta$, so the mean of $J'_{\theta,\beta}$ increases. Both probabilities are thus nonincreasing in $\theta$. Since $J'_{\theta,\beta}\geq0$, we have $q^{\rm nf}_{\ee}(\theta)\leq q^{\rm nf}_{\ii}(\theta)$.
\end{IEEEproof}

Acceptance thus decreases with the separation, opposite to random selection in Theorem~\ref{thm:acceptance}. Substituting~\eqref{eq:nf-intra} and~\eqref{eq:nf-inter} into Proposition~\ref{prop:power} below and into Theorem~\ref{thm:coverage} gives the mean powers and the coverage approximation under nearest-first selection.

\subsection{Request Accounting}
\label{sec:accounting}
We first integrate acceptance probabilities to count accepted requests by orbital type.

\begin{corollary}[Intra-orbit and inter-orbit request accounting]
\label{cor:type-counts}
For $\phi>0$, let $\overline q_{\ee}=(1-\cos\phi)^{-1}\int_0^\phi q_{\ee}(\theta)\sin\theta\dd\theta$. The expected numbers $\Eo[A_{\ii}]$ and $\Eo[A_{\ee}]$ of accepted intra-orbit and inter-orbit requests satisfy
\begin{equation}
 \Eo[A_{\ii}]=a_\phi q_{\ii},\qquad
 \Eo[A_{\ee}]=b\overline q_{\ee},
 \label{eq:type-accepted}
\end{equation}
and consequently $a_\phi q_{\ii}+b\overline q_{\ee}=\Eo[A]$.
\end{corollary}
\begin{IEEEproof}
Count accepted requests by summing their indicators over requesters. On the recipient's orbit, their angular intensity is $\mu/\pi$ and their acceptance probability is the constant $q_{\ii}$. Integration over $[0,\phi]$ gives the first identity. For the independent original Cox process, the angular intensity relative to the recipient is $(n/2)\sin\theta$. Integration of its two-point Palm acceptance probability gives the second identity. Every accepted request belongs to exactly one type, so their expected numbers sum to $\Eo[A]$.
\end{IEEEproof}

With one request message per requested null and one channel-description delivery per accepted null, the mean numbers of request messages and channel-description deliveries are $b+a_\phi$ and $\Eo[A]$. Equations~\eqref{eq:b-a} and~\eqref{eq:type-accepted} separate their orbital types. These are numbers of delivered messages. Message formats, control routes, and update intervals determine the bit volume, relay transmissions, and occupied resources.

\begin{example}[Update interval of the requests]
\label{ex:update}
The request sets depend only on satellite locations, which can be predicted by ephemerides. They change only when a satellite crosses the boundary of a request cap. For $n=1200$ and $b=10$, such a crossing occurs about every 10~seconds. When nulls are formed from user positions, as in Section~\ref{sec:channel}, a delivery carries one user position instead of a channel vector. The request-set update interval therefore follows from satellite motion rather than from the channel coherence time. This interval is distinct from the local beam-steering update interval. A satellite updates its steering vectors as the geometry changes.
\end{example}

\subsection{Mean Powers and the Request Angle}
\label{sec:angle-rule}
To evaluate received powers, we extend the acceptance probabilities to visible links by setting $q_{\ii}(\theta)=q_{\ii}\ind\{\theta\leq\phi\}$ and $q_{\ee}(\theta)=0$ for $\theta>\phi$. When $\phi=0$, no requests occur and we set both functions to zero.

\begin{proposition}[Mean received powers]
\label{prop:power}
The normalized mean desired and interference powers are
\begin{align}
 \Eo[G_0]&=M-\Eo[A],
 \label{eq:mean-G}\\
 \Eo[I]&=\frac{\mu}{\pi}\int_0^{\phi_v}
        [1-q_{\ii}(\theta)]\ell(\theta)\dd\theta\notag\\
 &\quad+\frac{n}{2}\int_0^{\phi_v}
        [1-q_{\ee}(\theta)]\ell(\theta)\sin\theta\dd\theta.
 \label{eq:mean-I}
\end{align}
Multiplication by $p_h$ gives the corresponding physical powers.
\end{proposition}
\begin{IEEEproof}
We condition on $A_0$ in Lemma~\ref{lem:beam} to obtain~\eqref{eq:mean-G}. For the interference, each accepted link contributes zero and each unaccepted link has a unit-mean exponential gain. We apply the Campbell formula separately to the serving orbit and to the other orbits. The two-point probabilities in Theorem~\ref{thm:acceptance} give the mean acceptance indicator for each orbital type and angular separation. Their angular intensities are $\mu/\pi$ and $(n/2)\sin\theta$, respectively. Finally, we integrate the remaining mean powers to obtain~\eqref{eq:mean-I}. This calculation does not require independence among acceptance events after averaging the geometry.
\end{IEEEproof}

Proposition~\ref{prop:power} gives the mean desired power and the mean interference as explicit functions of $\phi$. We rank request angles by the ratio of the mean desired power to the mean interference plus noise,
\begin{equation}
 \Phi(\phi)=\frac{M-\Eo[A]}{\Eo[I]+\nu}.
 \label{eq:power-ratio}
\end{equation}
We use this ratio as a simple criterion for selecting the request angle. For any null budget, Corollary~\ref{cor:global-pg} and Proposition~\ref{prop:power} give $\Eo[A]$ and $\Eo[I]$, so a one-dimensional search over $\phi$ gives the maximizer $\phi^\star$ of $\Phi$ without a coverage computation. Section~\ref{sec:num-design} compares this choice with the angle that maximizes the mean spectral efficiency.

\begin{remark}[Interpretation of the maximizer]
\label{rem:maximizer}
The maximizer has a simple interpretation when every request is accepted. Then $\Eo[A]=b+a_\phi$ by~\eqref{eq:load-mean}, and Proposition~\ref{prop:power} gives $\Eo[I]=\int_\phi^{\phi_v}\ell(\theta)[\mu/\pi+(n/2)\sin\theta]\dd\theta$. Both means therefore change with $\phi$ in proportion to the angular intensity $\mu/\pi+(n/2)\sin\phi$ of the satellites at the cap boundary. Hence $\mathrm d\log\Phi/\mathrm d\phi$ has the sign of $\ell(\phi)\Phi(\phi)-1$. The ratio $\Phi$ thus increases with $\phi$ only while the satellite at the cap boundary removes more interference, $\ell(\phi)$, than the cost $1/\Phi(\phi)$ of one antenna dimension relative to the interference plus noise. Since $\ell(0)=1$, even the first requests reduce $\Phi$ when $\Phi(0)\leq1$.
\end{remark}

\begin{example}[Received-power threshold]
\label{ex:threshold}
The request cap is also a received-power rule. Under nadir pairing, the large-scale received power of satellite $x$ relative to the serving satellite equals $\ell(\theta_x)$, which decreases in $\theta_x$. Requesting from all satellites within $\phi$ is therefore the same as requesting from all satellites whose relative received power exceeds $\ell(\phi)$. The threshold of $\phi^\star$ is $10\log_{10}\ell(\phi^\star)$ dB, and in practice, users already measure these powers for handover.
\end{example}

\begin{remark}[Several users per satellite]
\label{rem:multiuser}
The reasoning of Remark~\ref{rem:maximizer} extends to $S$ users per satellite, all at its nadir and served by zero forcing among themselves, which requires $L\leq M-S$. Each satellite in the cap then contributes $S$ requests, and each stream loses $S-1$ antenna dimensions. A satellite entering the cap thus adds $S$ requests but removes the interference of only one satellite. The derivative argument with $\Eo[A]=S(b+a_\phi)$ replaces $\Phi$ by $\Phi_S=(M-S+1-\Eo[A])/(S(\Eo[I]+\nu))$, so the maximizer of $\Phi_S$ shifts toward smaller request angles as $S$ grows. Fig.~\ref{fig:rate}(c) in Section~\ref{sec:num-design} compares this criterion with the mean spectral efficiency.
\end{remark}

\section{SINR Coverage and Spectral Efficiency}
\label{sec:sinr}
This section derives the SINR coverage probability and the mean spectral efficiency, which depend on the distribution of the interference rather than on its mean. We start from the exact coverage conditional on the constellation and average it under two approximations of the acceptance events: the first uses the probabilities of Theorem~\ref{thm:acceptance}, and the second conditions them on the serving load through the joint loads of a requesting pair.

\subsection{Exact Coverage Conditional on the Constellation}
Conditioning on the constellation fixes every request load and allows us to average acceptance decisions and fading. For a visible interferer, its conditional probability of accepting the typical user's request is $q_x(\Psi)=\min(1,L/R_x)\ind\{\theta_x\leq\phi\}$. On a requested link, $R_x\geq1$ because the typical user contributes one request. For fixed geometry, define
\begin{equation}
 F_\Psi(s)=e^{-s\nu}
 \prod_{\substack{x\in\Psi\setminus\{x_0\}\\\theta_x\leq\phi_v}}
 \left[q_x(\Psi)+\frac{1-q_x(\Psi)}{1+s\ell(\theta_x)}\right].
 \label{eq:conditional-LT}
\end{equation}

\begin{proposition}[Exact coverage conditional on the constellation]
\label{prop:conditional}
For every constellation $\Psi$,
\begin{equation}
 \Po(\SINR>\tau\mid\Psi)=
 \left.\sum_{j=0}^{M-\min(L,R_0)-1}
     \frac{(-s)^j}{j!}\frac{\mathrm d^jF_\Psi(s)}{\mathrm ds^j}
 \right|_{s=\tau}.
 \label{eq:exact-conditional-cov}
\end{equation}
\end{proposition}
\begin{IEEEproof}
Conditional on the constellation, acceptance decisions at different interferers are independent. At the typical user, their unaccepted interference gains are also independent exponentials. The Laplace transform of one interferer's power is therefore the factor in~\eqref{eq:conditional-LT}. Their product and the deterministic noise factor give $F_\Psi(s)=\E[e^{-s(I+\nu)}\mid\Psi]$.

The serving satellite accepts $\min(L,R_0)$ requests, a number determined by the same constellation. Its desired Gamma gain has integer shape $M-\min(L,R_0)$ and is conditionally independent of the other transmitters' powers. We expand the Gamma survival function at $\tau(I+\nu)$. Each term $\E[(I+\nu)^j e^{-s(I+\nu)}\mid\Psi]$ equals $(-1)^jF_\Psi^{(j)}(s)$. Substituting these terms into the expansion completes the proof.
\end{IEEEproof}

Proposition~\ref{prop:conditional} is exact for each constellation under the Rayleigh model. We approximate its average using two-point Palm acceptance probabilities or probabilities conditioned on the serving load.

\subsection{Coverage with Palm Acceptance Probabilities}
\label{sec:approx}
As a baseline, we replace $q_x(\Psi)$ by the two-point Palm acceptance probabilities $q_{\ii}(\theta_x)$ or $q_{\ee}(\theta_x)$. We retain $R_0$ and $A_0=\min(L,R_0)$ from the same geometry but do not use $R_0$ to adjust these probabilities. We assign independent Bernoulli acceptance indicators conditional on geometry. We denote the replacement interference by $\widetilde I$ and its performance quantities by tildes.

For $c\in\{\ii,\ee\}$, we define the factor for a visible satellite in the joint transform of $R_0$ and $\widetilde I$ by
\begin{equation}
 F_c(z,s,\theta)=z^{\ind\{\theta\leq\phi\}}
 \left[q_c(\theta)+\frac{1-q_c(\theta)}{1+s\ell(\theta)}\right].
 \label{eq:F-link}
\end{equation}
The factor containing $z$ counts the satellite as a request to the serving satellite whether or not the interferer accepts the typical user's request. Let $\omega_v(t)=\omega_{\phi_v}(t)$ and $\theta(t,\xi)=\arccos(\cos t\cos\xi)$ for arc position $\xi$ along an orbit at offset $t$. The corresponding orbit factors are
\begin{align}
 V_{\ii}(z,s)&=\exp\left\{\frac{\mu}{\pi}
 \int_0^{\phi_v}[F_{\ii}(z,s,\theta)-1]\dd\theta\right\},
 \label{eq:V-in}\\
 V_{\ee}(z,s,t)&=\exp\Bigg\{\frac{\mu}{\pi}
 \int_0^{\omega_v(t)}\notag\\
 &\qquad [F_{\ee}(z,s,\theta(t,\xi))-1]\dd\xi\Bigg\}.
 \label{eq:V-out}
\end{align}

\begin{theorem}[Joint transform and coverage with Palm acceptance probabilities]
\label{thm:coverage}
Under the approximation in Section~\ref{sec:approx}, the joint probability generating function of $R_0$ and Laplace transform of $\widetilde I+\nu$ is
\begin{align}
 \mathcal J(z,s)
 &:=\Eo[z^{R_0}e^{-s(\widetilde I+\nu)}]\notag\\
 &=e^{-s\nu}V_{\ii}(z,s)\notag\\
 &\quad\times\exp\left\{\lambda\int_0^{\phi_v}
 [V_{\ee}(z,s,t)-1]\cos t\dd t\right\}.
 \label{eq:joint-transform}
\end{align}
This holds for $|z|\leq1$ and $s\geq0$. Let $J_r(s)$ denote the coefficient of $z^r$ in $\mathcal J(z,s)$. Define $T_j f(s)=(-s)^j f^{(j)}(s)/j!$. Then
\begin{align}
 \pct(\tau)
 &=\left.\sum_{j=0}^{M-L-1}T_j\mathcal J(1,s)\right|_{s=\tau}
 \notag\\
 &\quad+\left.\sum_{r=0}^{L-1}
       \sum_{j=M-L}^{M-r-1}T_jJ_r(s)\right|_{s=\tau}.
 \label{eq:coverage-joint}
\end{align}
The second sum is empty when $L=0$. For $\tau=0$, we take the continuous limit, which equals one.
\end{theorem}
\begin{IEEEproof}
See Appendix~\ref{app:coverage}.
\end{IEEEproof}

In~\eqref{eq:joint-transform}, $V_{\ii}$ describes the additional serving orbit, while the outer exponential averages the other orbits. Their separate dependence on $\mu$ and $\lambda$ carries orbital grouping into SINR, rather than replacing it by the mean density. With $L=0$ or $\phi=0$, coverage reduces to maximum-ratio transmission with $M$ antenna dimensions.

Equation~\eqref{eq:coverage-joint} requires derivatives through order $M-1$ and coefficients through order $L-1$. At fixed numerical resolution, we evaluate these quantities without enumerating the satellites of a constellation. A simulation instead generates each constellation and enforces its request and acceptance decisions. We can therefore compare network configurations without repeating the simulation at every parameter point.

\subsection{Joint Loads at a Requesting Pair}
\label{sec:joint-loads}
Theorem~\ref{thm:coverage} assigns acceptance probabilities without conditioning on the serving load. Other users can request nulls from both the serving satellite and an interferer. The two request loads are therefore dependent. We derive their joint distribution to obtain acceptance probabilities conditioned on the serving load.

Consider the serving satellite $x_0$ and an interferer $x_1$ at separation $0<\theta\leq\phi$. Let $C_0$ and $C_1$ be their request caps. For an orbit $o$, let $d_{10}(o)$, $d_{01}(o)$, and $d_{11}(o)$ be the angular lengths of its intersections with $C_0\setminus C_1$, $C_1\setminus C_0$, and $C_0\cap C_1$, respectively. We define
\begin{align}
 g_o(z,w;\theta)=\exp\Big\{\frac{\mu}{2\pi}\big[&d_{10}(o)(z-1)
       +d_{01}(o)(w-1)\notag\\
       &+d_{11}(o)(zw-1)\big]\Big\}.
 \label{eq:two-cap-orbit}
\end{align}
A user's requests to $x_0$, $x_1$, or both give factors $z$, $w$, or $zw$, respectively. With the intensity measure $\lambda\rho$ of $\mathcal O$, we set
\begin{equation}
 \mathcal H(z,w;\theta)=\exp\left\{\lambda\int[g_o(z,w;\theta)-1]\,\rho(\mathrm do)\right\}.
 \label{eq:two-cap-background}
\end{equation}
For $i=0,1$, let $o_i(\beta)$ be the orbit through $x_i$ at orientation angle $\beta$. We set $U_i(z,w;\theta)=\pi^{-1}\int_0^\pi g_{o_i(\beta)}(z,w;\theta)\dd\beta$.

\begin{proposition}[Two-point Palm distribution of the joint loads]
\label{prop:joint-loads}
Let $G_c(z,w;\theta)$ be the joint probability generating function of $(R_0,R_{x_1})$ under the type-$c$ two-point Palm distribution.
\begin{align}
 G_{\ii}(z,w;\theta)&=zw\mathcal H(z,w;\theta)g_*(z,w;\theta),
 \label{eq:joint-load-in}\\
 G_{\ee}(z,w;\theta)&=zw\mathcal H(z,w;\theta)U_0(z,w;\theta)U_1(z,w;\theta),
 \label{eq:joint-load-out}
\end{align}
The leading $zw$ records the requests $u_{x_1}\to x_0$ and $u_0\to x_1$. The shared-orbit factor is
\begin{align}
 g_*(z,w;\theta)=\exp\Big\{\frac{\mu}{2\pi}\big[&\theta(z-1)+\theta(w-1)\notag\\
       &+(2\phi-\theta)(zw-1)\big]\Big\}.
 \label{eq:joint-load-shared}
\end{align}
These expressions hold for $|z|,|w|\leq1$.
\end{proposition}
\begin{IEEEproof}
On a fixed orbit, the three disjoint cap portions contain independent Poisson numbers of satellites. Their probability generating functions multiply to give~\eqref{eq:two-cap-orbit}. We then apply the probability generating functional of the Poisson process of orbits to obtain~\eqref{eq:two-cap-background} for the original Cox process.

For an intra-orbit pair, the two-point Palm distribution inserts one shared orbit and both satellites. The other satellites on this orbit form a Poisson process. Its two cap intervals have length $2\phi$, overlap $2\phi-\theta$, and exclusive lengths $\theta$, giving~\eqref{eq:joint-load-shared}. The mutual requests supply $zw$ in~\eqref{eq:joint-load-in}.

An inter-orbit pair inserts two independent orbits through the specified satellites. Averaging over the other satellites on these two orbits gives $U_0U_1$. Since these orbits are independent of the original Cox process, including the mutual requests gives~\eqref{eq:joint-load-out} and completes the proof.
\end{IEEEproof}

Overlapping caps correlate loads even in a PPP or BPP. Equations~\eqref{eq:joint-load-in}--\eqref{eq:joint-load-shared} additionally retain a shared orbit or two distinct orbits through $g_*$ or $U_0U_1$. Their dependence on $\mu$ and the dependence of $\mathcal H$ on $\lambda$ cannot be recovered from $n$ alone.

Let $p_c(r_0,r_1;\theta)$ be the coefficient of $z^{r_0}w^{r_1}$ in $G_c(z,w;\theta)$. For a set $B$ of possible serving loads, the acceptance probability conditioned on that event is
\begin{equation}
 q_{c,B}(\theta)=
 \frac{\displaystyle\sum_{r_0\in B}\sum_{r_1\geq1}
             \min(1,L/r_1)p_c(r_0,r_1;\theta)}
      {\displaystyle\sum_{r_0\in B}\sum_{r_1\geq1}p_c(r_0,r_1;\theta)}.
 \label{eq:q-load-conditioned}
\end{equation}
The denominator must use the two-point Palm distribution because the specified interferer and its orbit change the load distribution. We set $q_{c,B}=0$ for an impossible event or $\theta>\phi$. Taking all loads recovers Theorem~\ref{thm:acceptance}. A singleton $B=\{r_0\}$ retains acceptance conditioned on $R_0=r_0$, which can depend on $\theta$ for either orbital type.

\subsection{Coverage with Serving-Load Conditioning}
\label{sec:conditioned-sinr}
Loads above the null budget leave the same number of antenna dimensions. Competition at interferers can still differ. We obtain the conditional acceptance probabilities for Theorem~\ref{thm:conditioned-coverage} from Proposition~\ref{prop:joint-loads} through~\eqref{eq:q-load-conditioned}.

We partition the loads into classes $B_1,\ldots,B_{k_{\max}}$ with constant desired Gamma shape. Each load $r<L$ forms its own class. The other classes are finite intervals contained in $\{L,L+1,\ldots\}$, except for a final interval containing all remaining loads. For $r\in B_k$, the desired Gamma shape is $d_k=M-\min(L,r)$. On a constellation with $R_0\in B_k$, we replace a type-$c$ interferer's acceptance probability by $q_{c,B_k}(\theta)$ from~\eqref{eq:q-load-conditioned}. As in Section~\ref{sec:approx}, only the Bernoulli acceptance marks are approximated. We denote the resulting interference by $I_{\rm cond}$.

For each $k$, we form $\mathcal J_k(z,s)$ using~\eqref{eq:F-link}--\eqref{eq:joint-transform}, with $q_c$ replaced by $q_{c,B_k}$ for both orbital types. In $\mathcal J_k$, these acceptance probabilities apply for every value of the serving load. To select $R_0\in B_k$, we apply to a generating function $f(z)$ the operator $\mathcal P_B f=\sum_{r\in B}f^{(r)}(0)/r!$. This operator sums the coefficients indexed by $B$. When applied to $\mathcal J_k(z,s)$, it acts on $z$ with $s$ held fixed.

\begin{theorem}[Coverage with serving-load conditioning]
\label{thm:conditioned-coverage}
Under the approximation just specified, the coverage probability is
\begin{equation}
 p_{\rm cond}(\tau)=
 \left.\sum_{k=1}^{k_{\max}}\sum_{j=0}^{d_k-1}
   T_j\big(\mathcal P_{B_k}\mathcal J_k(z,s)\big)\right|_{s=\tau}.
 \label{eq:conditioned-coverage}
\end{equation}
For the final class $B_{k_{\max}}=\{r_*,r_*+1,\ldots\}$,
\begin{align}
 \mathcal P_{B_{k_{\max}}}\mathcal J_{k_{\max}}
    &=\mathcal J_{k_{\max}}(1,s)\notag\\
    &\quad-\sum_{r=0}^{r_*-1}\frac{1}{r!}
      \frac{\partial^r\mathcal J_{k_{\max}}}{\partial z^r}(0,s).
 \label{eq:class-tail}
\end{align}
Thus, this finite-class expression includes arbitrarily large serving loads.
\end{theorem}
\begin{IEEEproof}
See Appendix~\ref{app:conditioned}.
\end{IEEEproof}

\begin{corollary}[Preserved conditional mean interference]
\label{cor:conditional-moment}
For every class $B_k$, the conditional approximation satisfies
\begin{equation}
 \Eo[\ind\{R_0\in B_k\}I_{\rm cond}]
   =\Eo[\ind\{R_0\in B_k\}I].
 \label{eq:conditional-mean-exact}
\end{equation}
It also preserves $\Eo[G_0I]$ and the covariance of $G_0$ and $I$.
\end{corollary}
\begin{IEEEproof}
We apply the Campbell formula to the interference sum while retaining the load event. For a specified interferer, the actual mean acceptance indicator on that event equals the numerator of~\eqref{eq:q-load-conditioned} under its two-point Palm distribution. The replacement indicator has mean equal to $q_{c,B_k}$ multiplied by the denominator of that equation. These expressions are equal. The path gain is fixed by the pair separation, and the unaccepted fading gain has mean one. Integrating each contribution over separation and orbital type proves~\eqref{eq:conditional-mean-exact}.

Within class $B_k$, the desired power has mean $d_k$ and is conditionally independent of the other transmitters' powers. We multiply the preceding identity by $d_k$ and sum over $k$ to show that the mixed moment $\Eo[G_0I]$ is preserved. The separate means of $G_0$ and $I$ are preserved as well, which proves the covariance statement.
\end{IEEEproof}

\begin{remark}[Sources of approximation error]
\label{rem:error}
The SINR approximation retains the class-conditional means and covariance in Corollary~\ref{cor:conditional-moment} while approximating joint acceptance events among interferers within each class. Its error therefore comes from the dependence among these acceptance events. This dependence grows in three situations: (i) nearby interferers on one orbit share many requesters when $\mu\phi$ is large; (ii) the request caps of different interferers overlap when $\phi$ is large; and (iii) when $L$ is much smaller than the mean load, the acceptance of each interferer depends strongly on its own load, which the serving-load classes do not resolve. Section~\ref{sec:num-accuracy} tests these situations.
\end{remark}

\subsection{Spectral Efficiency}
\begin{corollary}[Mean spectral efficiency]
\label{cor:rate}
The mean spectral efficiency satisfies
\begin{equation}
 \mathcal R=\int_0^\infty\pc(2^r-1)\dd r
       \leq\log_2\left(1+\frac{M}{\nu}\right)<\infty.
 \label{eq:rate-exact}
\end{equation}
For the approximation in Section~\ref{sec:approx}, $\widetilde{\mathcal R}=\int_0^\infty\pct(2^r-1)\dd r$ with $\pct$ given by~\eqref{eq:coverage-joint}. For the serving-load-conditioned approximation, replace $\pct$ by $p_{\rm cond}$ in this integral. We denote the resulting mean by $\mathcal R_{\rm cond}$. The same upper bound holds for both approximations.
\end{corollary}
\begin{IEEEproof}
We integrate the survival probability of the nonnegative random variable $\log_2(1+\SINR)$ to obtain~\eqref{eq:rate-exact}. Also, $\SINR\leq G_0/\nu$ and $\Eo[G_0]\leq M$. Jensen's inequality gives the upper bound. Applying the same argument to the explicitly approximated interference gives $\widetilde{\mathcal R}$ and its bound, which completes the proof.
\end{IEEEproof}

\subsection{Line-of-Sight Channels and Nulls Formed from User Positions}
\label{sec:channel}
The request loads, the acceptance probabilities, and the joint loads depend only on the constellation and the nulling protocol, so they hold for every channel model. The mean powers and the SINR results additionally use the Rayleigh gains of Section~\ref{sec:beam}.

LEO links are dominated by a line-of-sight component~\cite{3gpp_ntn}. For a half-wavelength uniform planar array, this component is a steering vector $\mathbf a(\boldsymbol\psi)$ whose direction $\boldsymbol\psi$ follows from the positions of the satellite and the user. Proposition~\ref{prop:power} uses the Rayleigh benchmark. Under line-of-sight channels, the desired direction and the accepted directions depend on the geometry, so the desired-power loss of a null and the mean gain of an unaccepted link generally differ from those of the benchmark. Section~\ref{sec:num-robust} therefore evaluates these gains with explicit arrays.

In practice, fast-fading channel information is difficult to deliver to an interferer, because the downlink and uplink use different frequencies and the feedback delay exceeds the coherence time. A satellite can instead form nulls from the positions of its accepted requesters, which it knows from the request messages and its ephemeris. Let the channel be Rician with factor $K$,
\begin{equation}
 \mathbf h_{x,u}=\sqrt{\tfrac{K}{K+1}}\,e^{\jmath\varphi}\mathbf a(\boldsymbol\psi_{x,u})
 +\sqrt{\tfrac{1}{K+1}}\,\mathbf g_{x,u},
 \label{eq:rician}
\end{equation}
with uniform phase $\varphi$ and $\mathbf g_{x,u}\sim\mathcal{CN}(\mathbf 0,\mathbf I_M)$. Replacing the channels in~\eqref{eq:projector} and~\eqref{eq:beam} by steering vectors cancels the line-of-sight component of every accepted requester. The scattered component is independent of the beam, so the interference gain of an accepted requester is exponential with mean $\epsilon^2=1/(K+1)$. The same leakage arises when nulls are formed from channel estimates whose errors have variance $\epsilon^2$ per element and are independent of the estimates, so $\epsilon^2$ also measures the estimation error. Errors in the satellite ephemeris, user position, or array attitude can prevent the nulls from fully canceling line-of-sight interference.

This residual leakage replaces the zero gain of Lemma~\ref{lem:beam}. Under the Rayleigh benchmark for the other gains, it multiplies the benefit of each accepted request by $1-\epsilon^2$, whereas each null still removes one dimension from the desired beam. In the sign of $\mathrm d\log\Phi/\mathrm d\phi$, the term $\ell(\phi)$ is therefore approximately replaced by $(1-\epsilon^2)\ell(\phi)$. Under this benchmark approximation, a weaker line-of-sight component reduces the request angle selected by the mean-power criterion. Even the first requests reduce $\Phi$ when $(1-\epsilon^2)\Phi(0)\leq1$.

\section{Numerical Evaluation}
\label{sec:numerical}
We first compare the analysis with simulations in Section~\ref{sec:num-accuracy}. Section~\ref{sec:num-design} examines how antenna resources, the number of users per satellite, and orbital structure affect the best request angle. Sections~\ref{sec:num-robust} and~\ref{sec:starlink-validation} evaluate the channel and user-location assumptions and the fit to Starlink positions. Section~\ref{sec:num-policy} compares request-selection rules and frequency reuse.

\subsection{Parameters and Simulation Procedure}
Unless otherwise stated, we use the default values in Table~\ref{tab:parameters}. We specify the request angle through the mean cap population $b$ in~\eqref{eq:b-a}, so that $\phi=\arccos(1-2b/n)\leq\phi_v$ with $n=1200$. For example, $b=10$ corresponds to $\phi\approx10.5^\circ$. We fix the total transmit power, element gain, and noise while varying $M$. The mean noise-only nadir signal-to-noise ratio (SNR) under maximum-ratio transmission is then $M/\nu$, or $20$, $23$, and $26$~dB for $M=8$, $16$, and $32$. Monte Carlo (MC) simulations enforce every request and acceptance decision in each constellation and average over the scheduled links. In the figures, lines show the analytical expressions and markers show the simulations, unless stated otherwise.

\subsection{Accuracy of the Analysis}
\label{sec:num-accuracy}
Before the formulas are used for design, we check the three stages of the analysis in turn: the request loads, the acceptance probabilities, and the coverage approximation.

\begin{figure}
\centering
\includegraphics[width=\columnwidth]{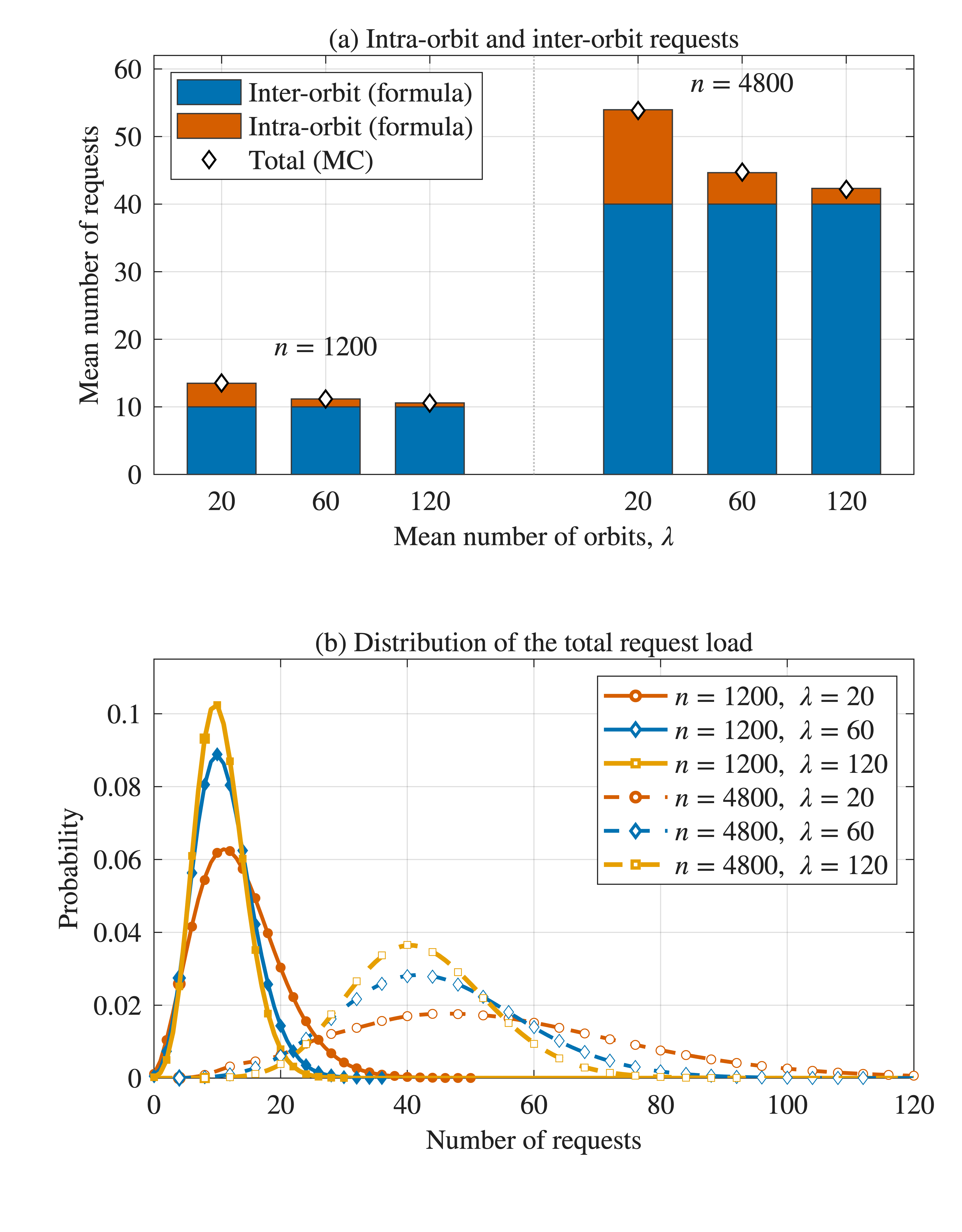}
\caption{Request loads from Theorem~\ref{thm:load}. (a) Bars separate inter-orbit and intra-orbit means. Diamonds show the simulated total mean. (b) Solid and dashed lines show distributions for $n=1200$ and $4800$.}
\label{fig:load}
\end{figure}

We first test how orbital grouping changes the request loads at equal population. Fig.~\ref{fig:load} shows the loads for $n=1200$ and $4800$ with $\lambda=20,60,120$ and $\mu=n/\lambda$, at a common request angle that gives $b=10$ and $40$, respectively. The markers follow Theorem~\ref{thm:load}. Fewer, denser orbits raise the intra-orbit mean and broaden the load distribution, whereas the inter-orbit mean remains $b$.

At fixed $\lambda$ and request angle, the mean grows linearly with $\mu$, but the excess variance in~\eqref{eq:pair-variance} grows quadratically. Adding satellites to existing orbits therefore increases request variability faster than the mean. This excess variance, which a PPP of the same mean lacks, lowers the acceptance examined next.

\begin{figure*}[t]
\centering
\subfloat[Fraction of accepted requests.]{\includegraphics[width=0.32\textwidth]{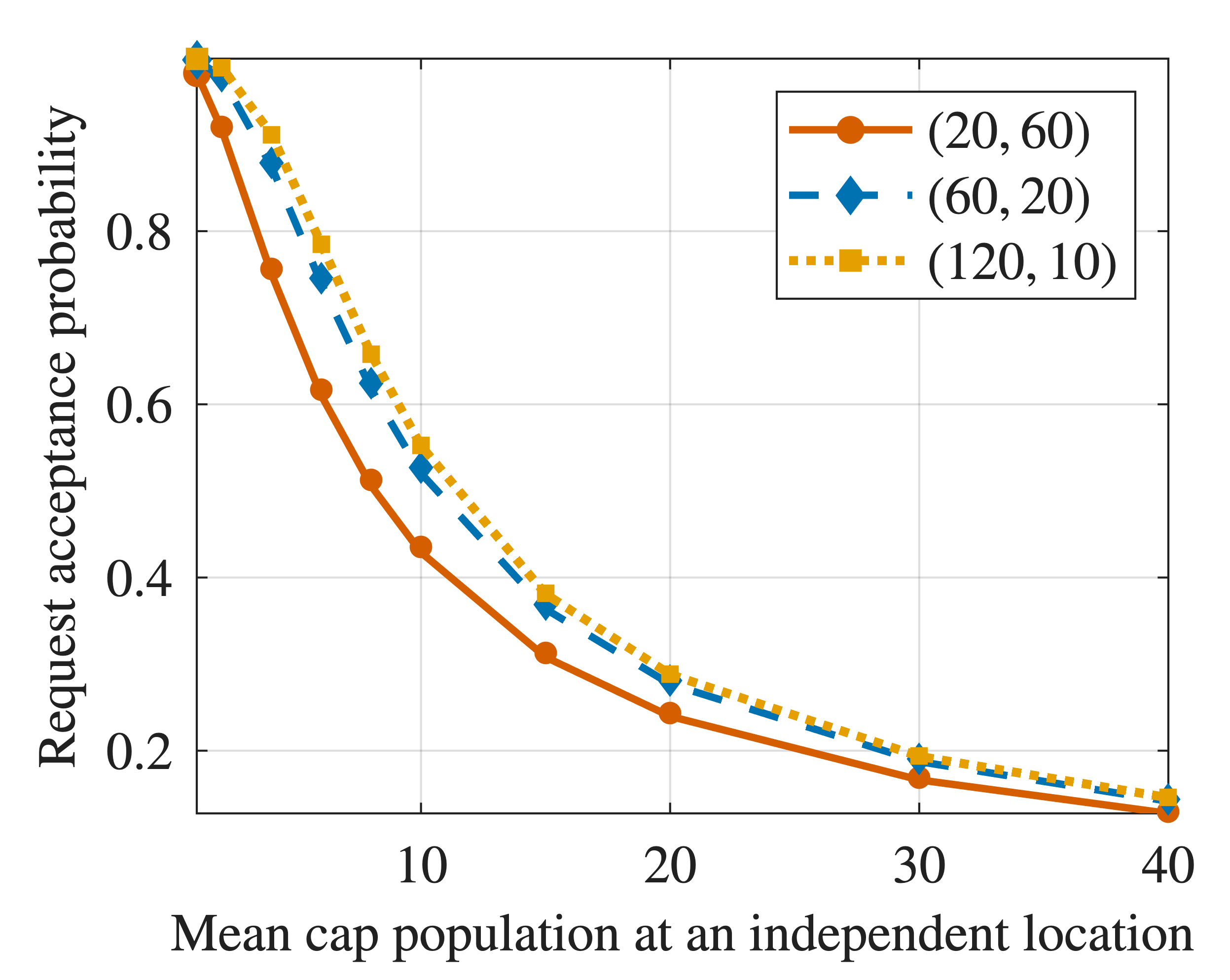}}\hfill
\subfloat[Acceptance by orbital type and separation.]{\includegraphics[width=0.32\textwidth]{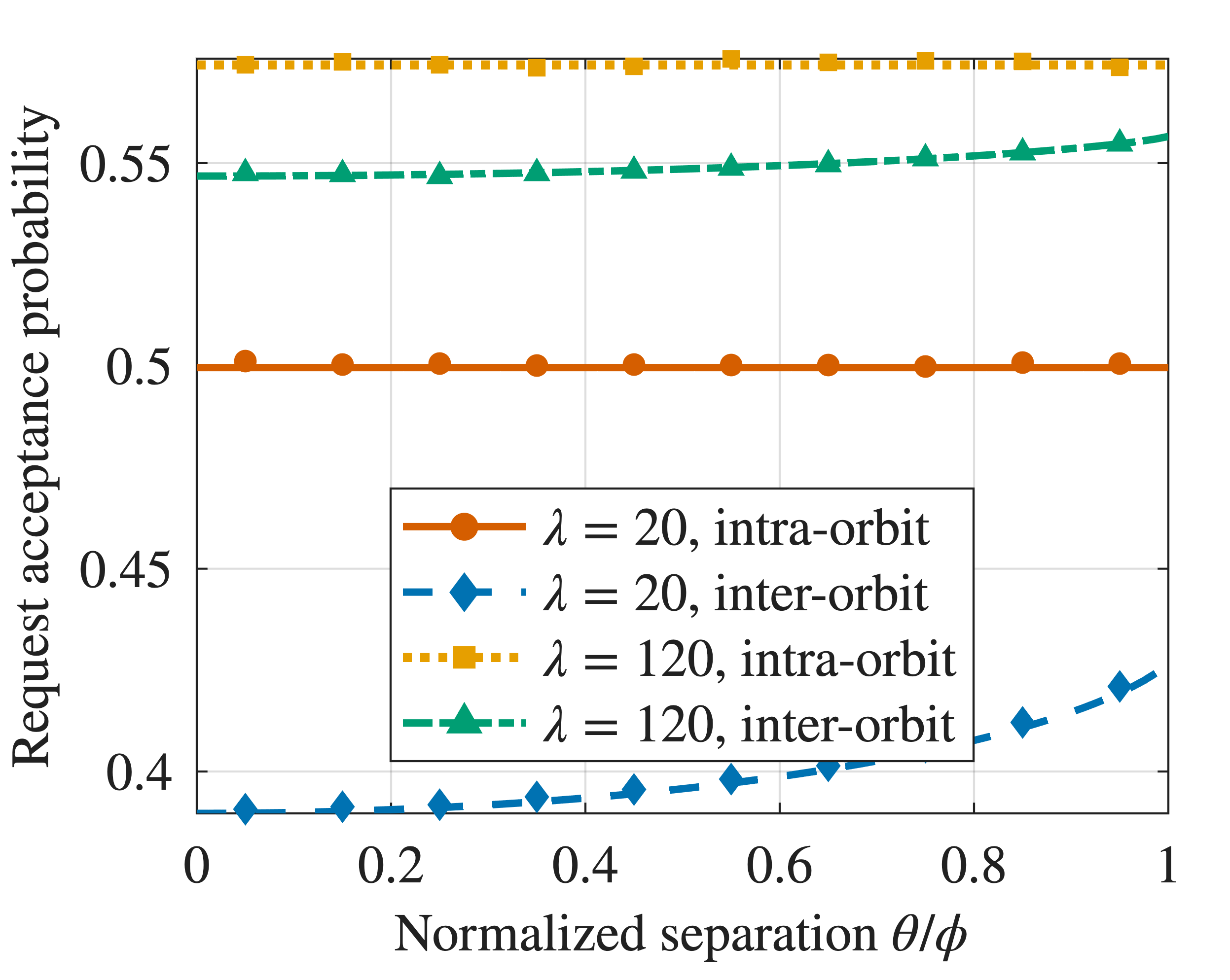}}\hfill
\subfloat[Nearest-first and random selection.]{\includegraphics[width=0.32\textwidth]{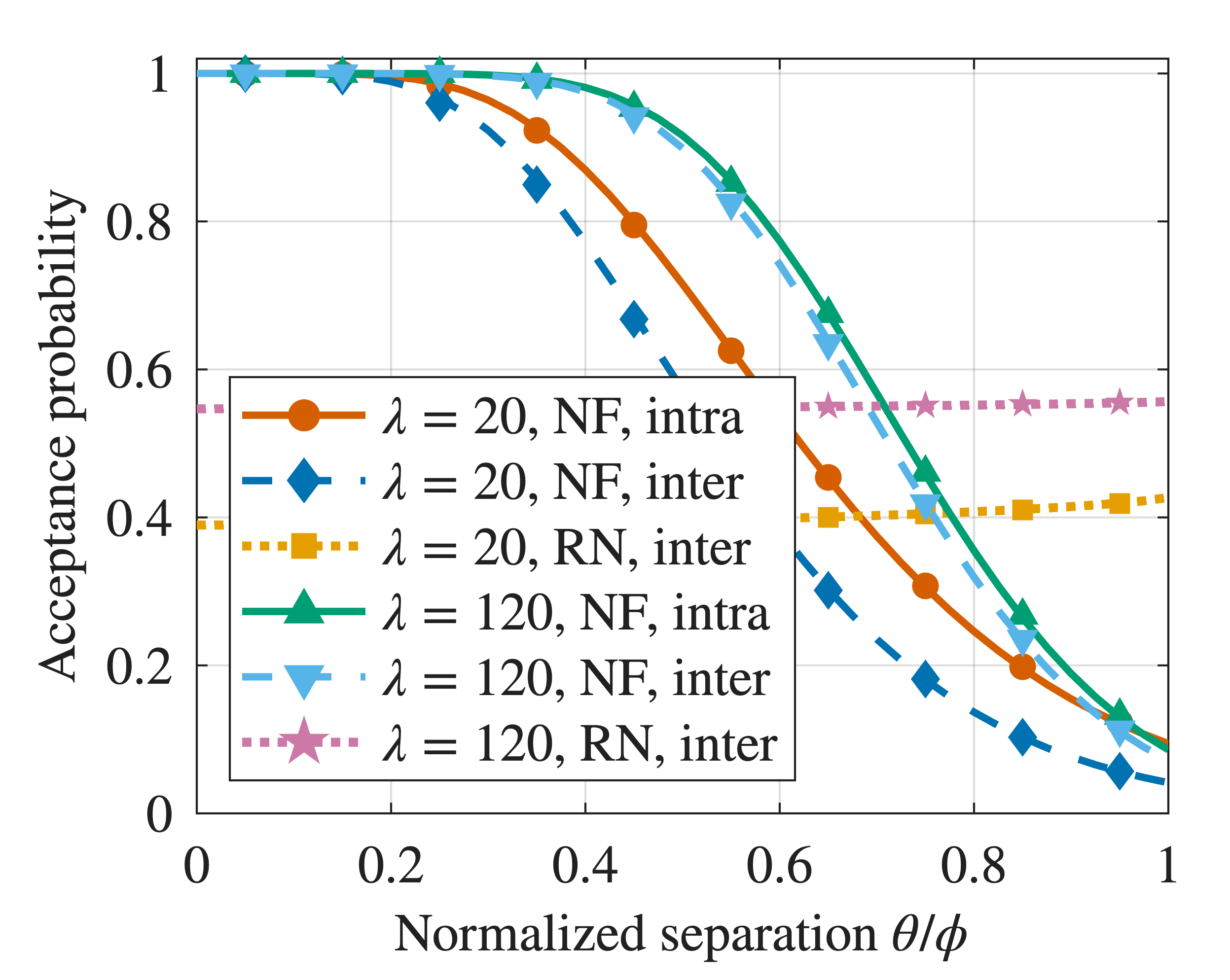}}
\caption{Acceptance at $n=1200$ with $M=8$ and $L=6$. Panel (a) uses the pairs $(\lambda,\mu)$ in Table~\ref{tab:parameters}. Panels (b) and (c) fix $b=10$ and $\lambda=20,120$. In panel (c) and in Fig.~\ref{fig:robust}(c), NF and RN denote nearest-first and random selection.}
\label{fig:acceptance}
\end{figure*}

We next test whether orbital type changes protection at equal distance and null budget. Fig.~\ref{fig:acceptance} shows the acceptance probabilities of Corollary~\ref{cor:global-pg}, Theorem~\ref{thm:acceptance}, and Proposition~\ref{prop:nearest}. The markers follow these exact probabilities. Larger caps and denser orbits reduce the fraction of accepted requests in Fig.~\ref{fig:acceptance}(a). In Fig.~\ref{fig:acceptance}(b), intra-orbit acceptance is constant, whereas inter-orbit acceptance is lower and increases toward the cap boundary.

The orbit of an inter-orbit requester supplies additional competing requests. Orbital type therefore affects protection even at equal distance and null budget. Under nearest-first selection in Fig.~\ref{fig:acceptance}(c), acceptance decreases with the separation instead, and inter-orbit requests remain less likely to be accepted. The orbital effect thus persists under both selection rules.

\begin{figure}[!tb]
\centering
\includegraphics[width=0.8\linewidth]{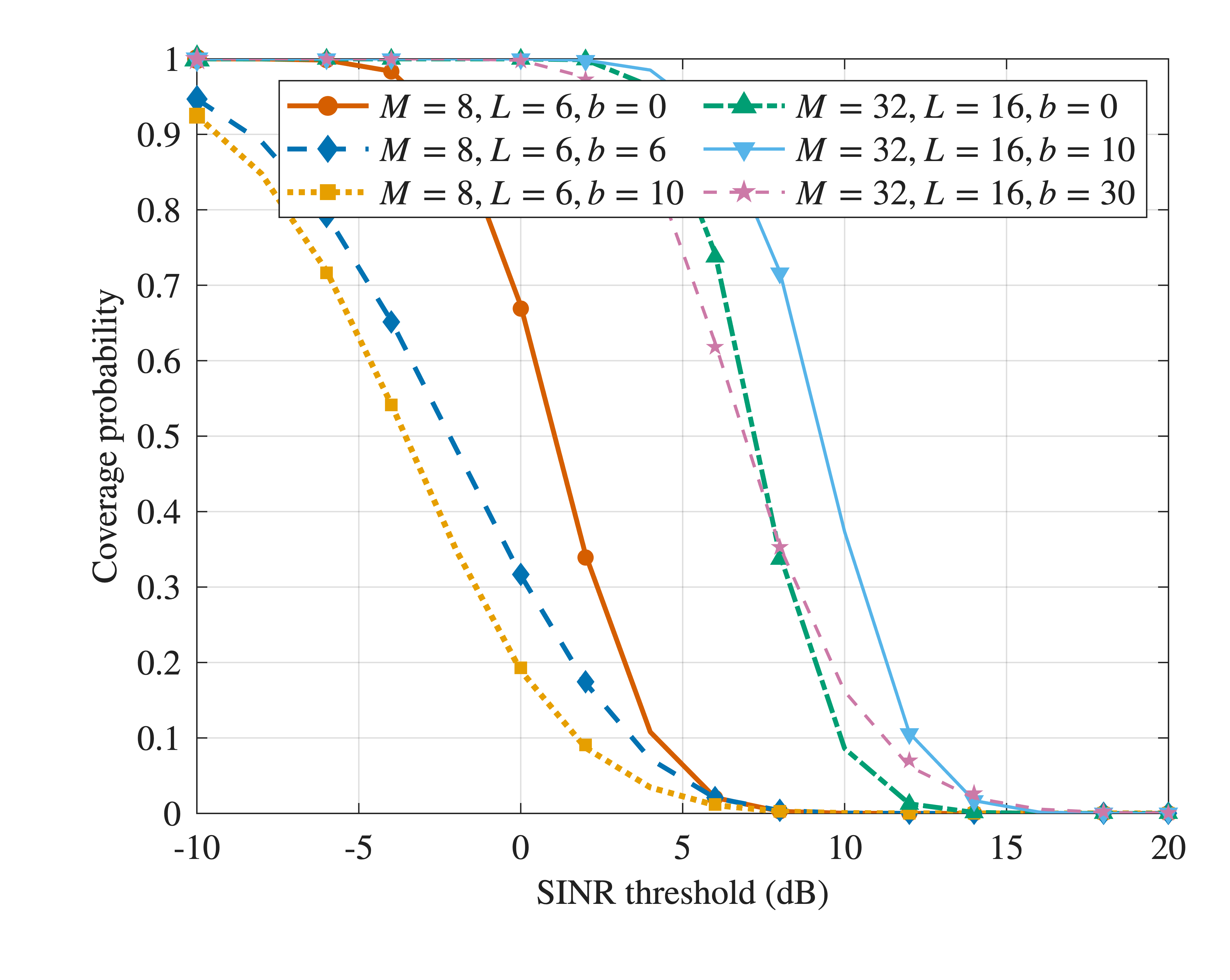}
\caption{SINR coverage at $(\lambda,\mu)=(60,20)$. Lines show Theorem~\ref{thm:conditioned-coverage}.}
\label{fig:conditional-coverage}
\end{figure}

Finally, we test the coverage approximation, the only stage of the analysis that is not exact. Fig.~\ref{fig:conditional-coverage} compares Theorem~\ref{thm:conditioned-coverage} with simulations. Larger request caps reduce coverage with eight antennas. With 32 antennas, a moderate cap improves coverage, but further enlargement loses part of the benefit. The approximation follows the simulation in both cases.

Additional simulations cover the three situations of Section~\ref{sec:conditioned-sinr}: 60 satellites per orbit, caps with $b=40$, and fully used null budgets. Across the twelve tested cases, the serving-load-conditioned approximation has a maximum absolute coverage error of about $0.024$ and a maximum relative spectral-efficiency error of about $3\%$. It is more accurate than the unconditioned approximation in all twelve cases. The simulations also confirm the moment identities of Theorem~\ref{thm:load}, Corollary~\ref{cor:global-pg}, and Proposition~\ref{prop:power}. We use the serving-load-conditioned approximation in the design study that follows.

\subsection{Antenna Resources, Request Angle, and Orbital Structure}
\label{sec:num-design}
\label{sec:geometry-benchmarks}

\begin{figure*}[t]
\centering
\subfloat[Different numbers of antennas with $L=6$.]{\includegraphics[width=0.32\textwidth]{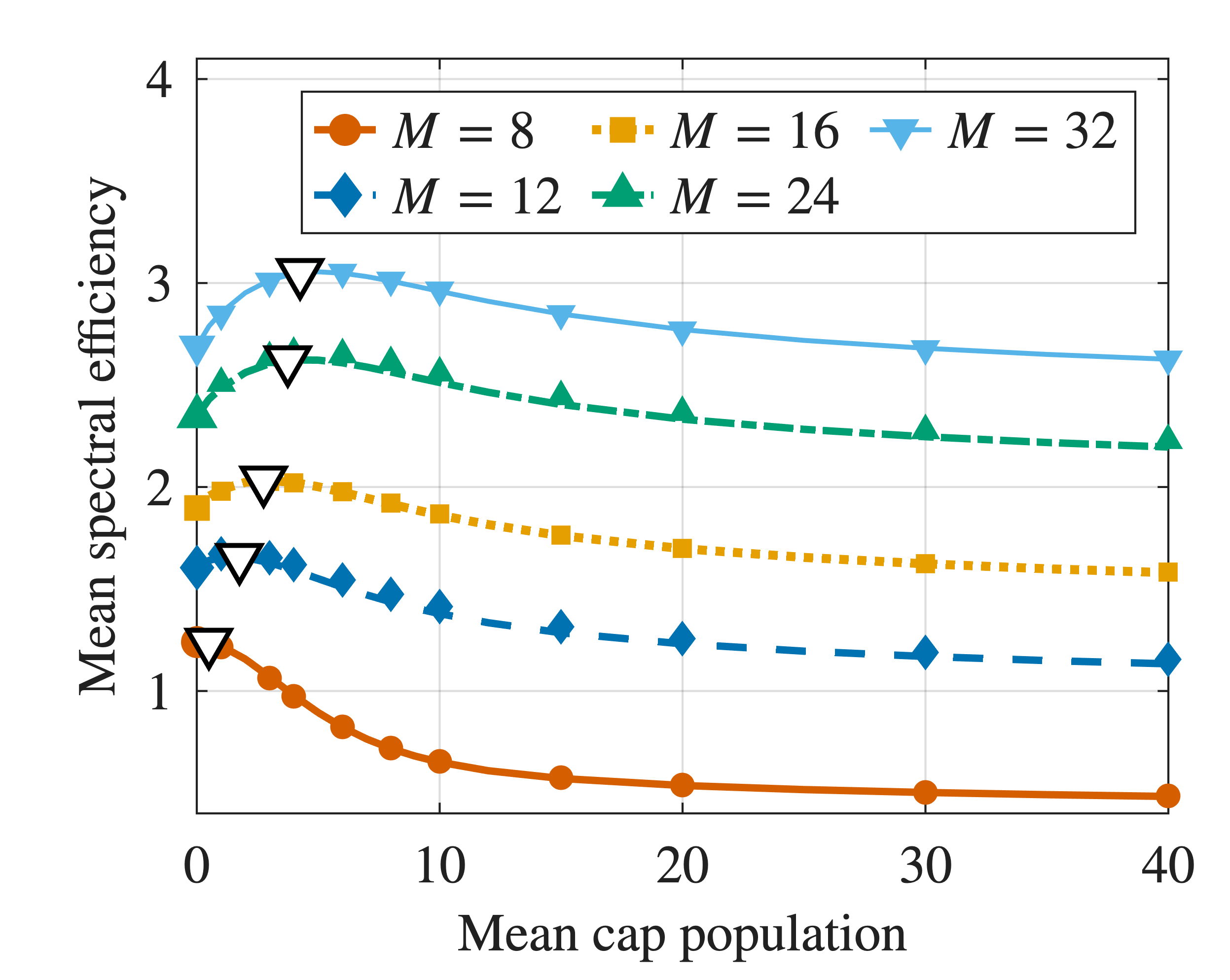}}\hfill
\subfloat[Different null budgets with $M=32$.]{\includegraphics[width=0.32\textwidth]{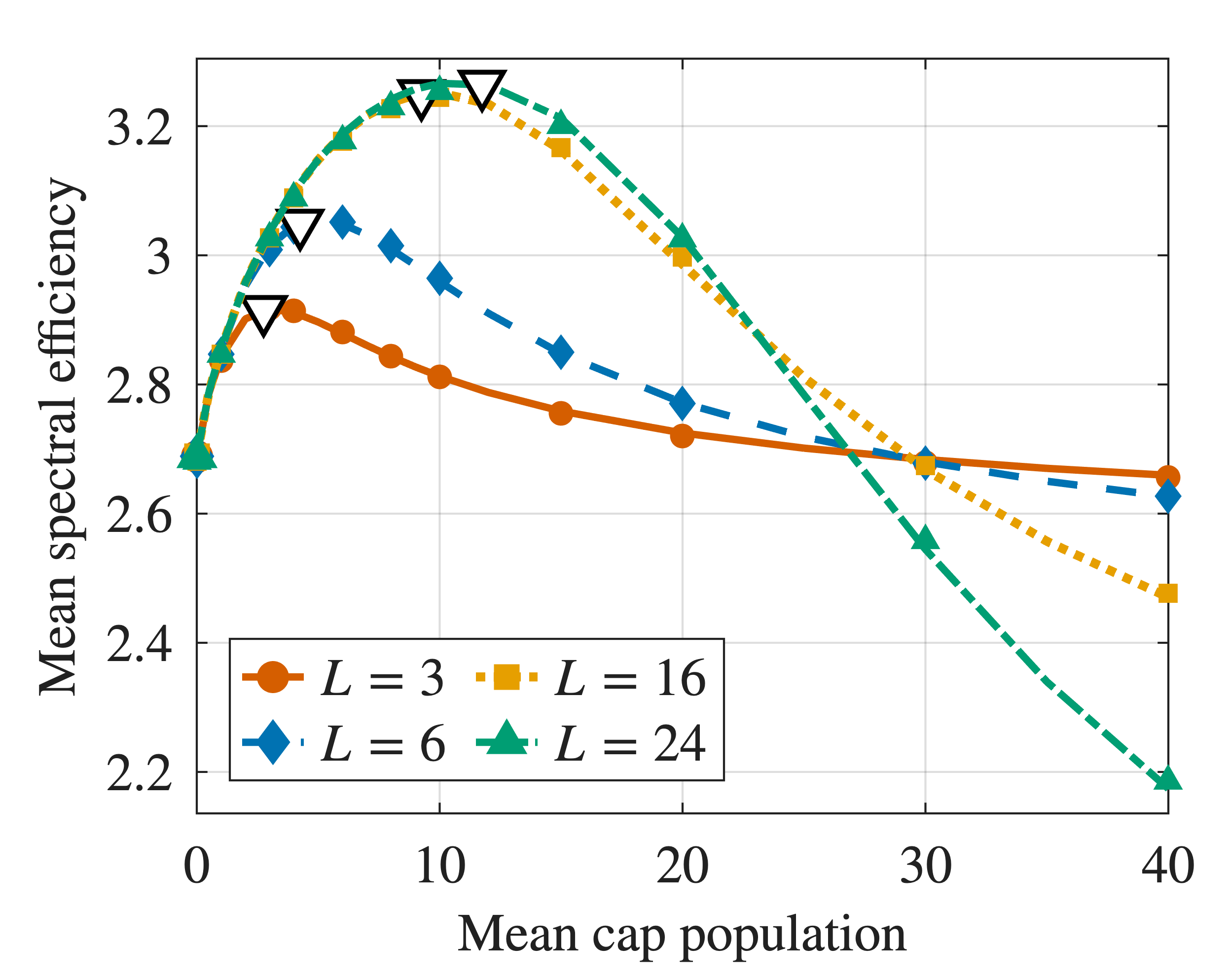}}\hfill
\subfloat[$S$ users with $M=32$ and $L=16$.]{\includegraphics[width=0.32\textwidth]{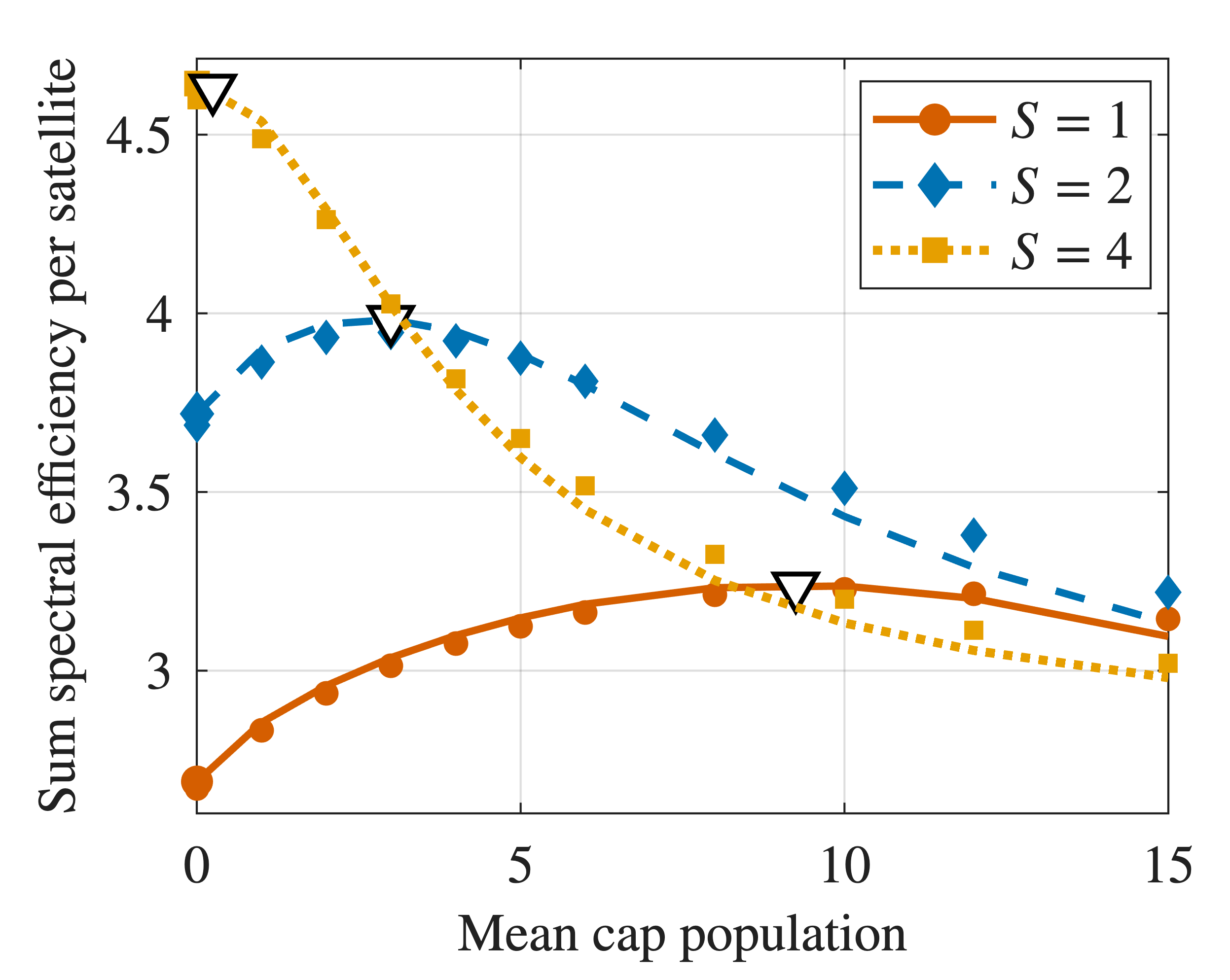}}
\caption{Mean spectral efficiency at $(\lambda,\mu)=(60,20)$ and fixed power and noise. In panels (a) and (b), lines show the serving-load-conditioned formula. In panel (c), lines show the sum spectral efficiency per satellite from the extension of Theorem~\ref{thm:coverage} to $S$ users. At $b=0$, no nulls are requested from neighboring satellites. Open triangles mark the request angle that maximizes~\eqref{eq:power-ratio}, or $\Phi_S$ in panel (c).}
\label{fig:rate}
\end{figure*}

With $M=8$ and $L=6$, no nulling gives the largest rate in Fig.~\ref{fig:rate}(a). The same budget yields gains of about $3\%$, $7\%$, and $14\%$ for $M=12$, $16$, and $32$, at $b=1$, $3$, and $5$. Additional antennas reduce the relative desired-signal cost of a fixed number of nulls and allow a larger useful request range. These conclusions remain when we fix the no-nulling nadir SNR at $20$~dB for every $M$.

With $M=32$ and $L=16$ in Fig.~\ref{fig:rate}(b), the rate rises from $2.69$ without nulling to $3.25$ bit/s/Hz at $b=10$. Larger caps eventually reduce the rate, because weaker interferers add competing requests and consume antenna dimensions. Raising $L$ to 24 gives little additional peak gain and a larger penalty for wide caps. Request angle and null budget must therefore be chosen together.

The open triangles in Fig.~\ref{fig:rate} mark the request angles selected by the mean-power criterion in~\eqref{eq:power-ratio}. It selects almost no nulling for $M=8$. For $M=32$, it selects $b=4.25$ with $L=6$ and $b=9.25$ with $L=16$. The corresponding rate maxima occur at the tested values $b=5$ and $b=10$.

Across the other pairs $(\lambda,\mu)$, fewer satellites per orbit at the same mean population allow a larger request angle because intra-orbit requests then compete less for each null budget. A satellite can use the mean-power criterion to select its request angle, or the equivalent received-power threshold, from $M$, $L$, and the orbital parameters without a coverage computation.

The results so far assume one user per satellite on each resource. In Fig.~\ref{fig:rate}(c), each satellite serves $S$ users at its nadir by zero forcing among them. We retain independent Rayleigh channels and divide the fixed total transmit power equally among the $S$ streams. For the lines, we extend Theorem~\ref{thm:coverage} by replacing the average of the $S$ interference gains of an unaccepted interferer with a $\GammaDist(S,1/S)$ variable. This replacement is an additional approximation, because the zero-forcing beams of different streams are generally not orthogonal. The markers come from simulations that form explicit zero-forcing beams.

The best request angle shrinks from about $b=10$ for $S=1$ to $b=3$ for $S=2$, and nulling no longer helps for $S=4$. The maximizer of $\Phi_S$ in Remark~\ref{rem:multiuser} follows this shift. Without nulling, four users reach a sum rate of $4.6$ bit/s/Hz per satellite, which exceeds the best rate of one user with nulling by about $40\%$. Nulling is most useful among the tested cases when a satellite serves one user per resource, as in dedicated narrow-beam service.

\begin{figure*}[t]
\centering
\subfloat[Spectral efficiency versus cap size.]{\includegraphics[width=0.32\textwidth]{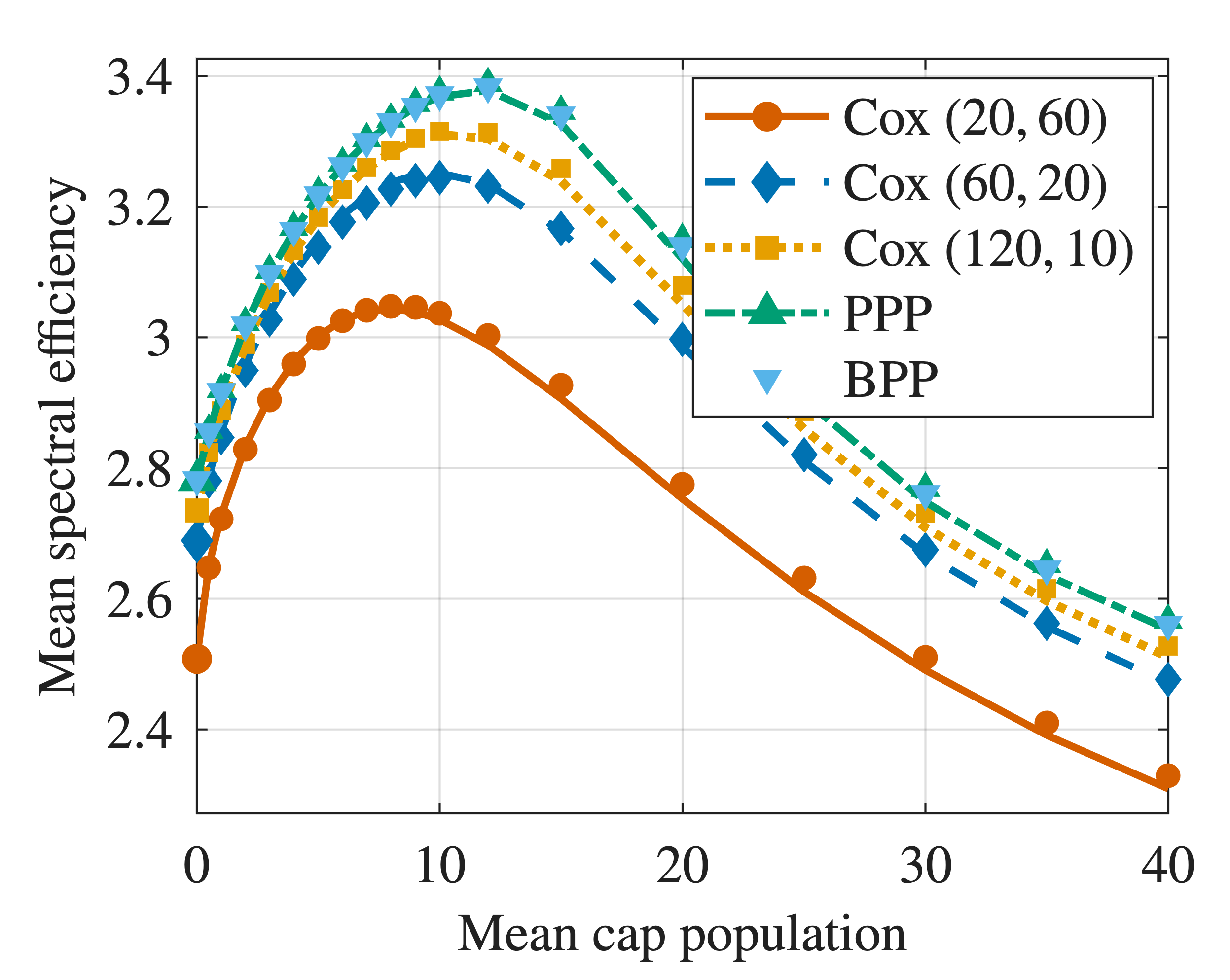}}\hfill
\subfloat[Coverage at $b=10$.]{\includegraphics[width=0.32\textwidth]{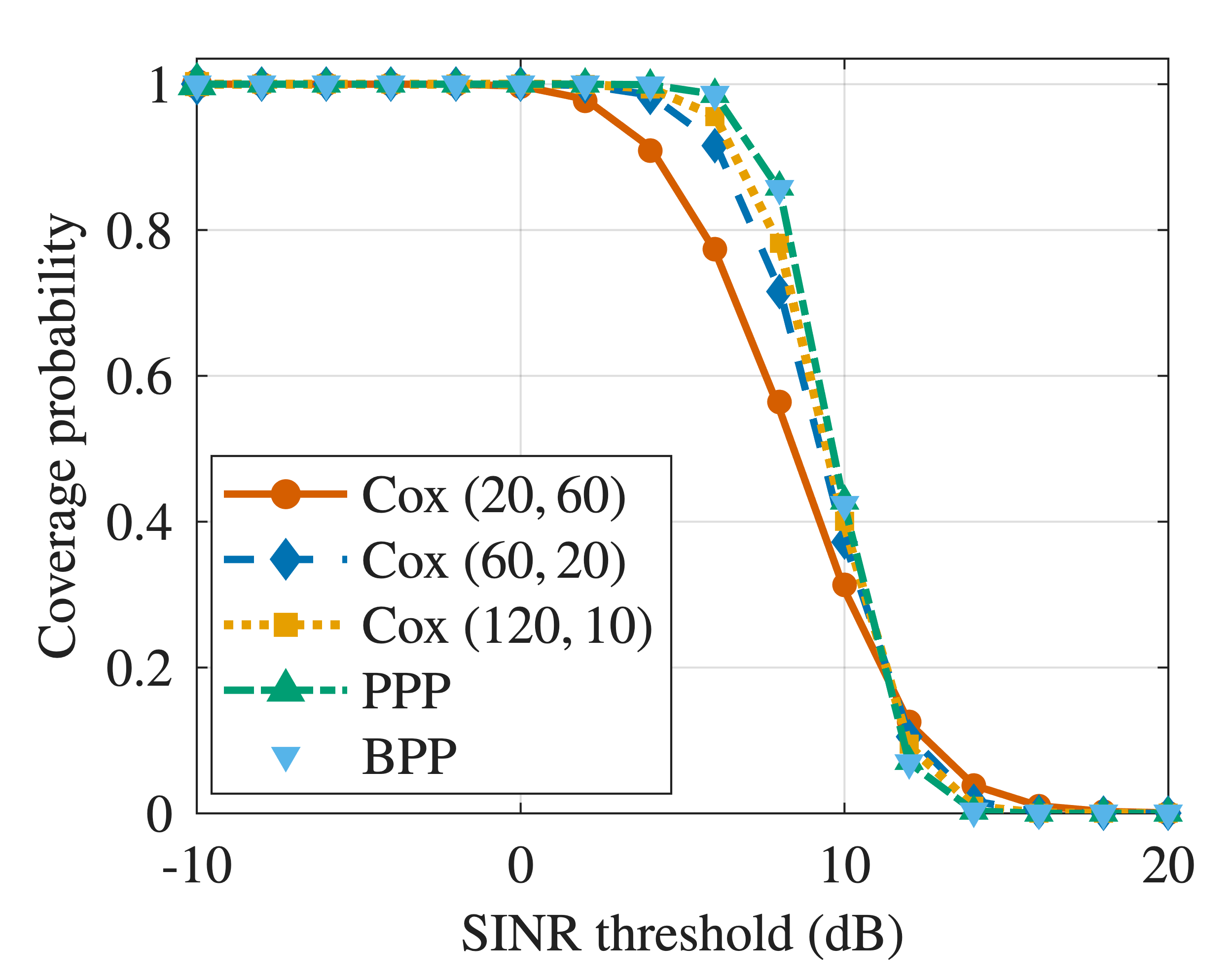}}\hfill
\subfloat[Difference of the Cox rate from the PPP rate.]{\includegraphics[width=0.32\textwidth]{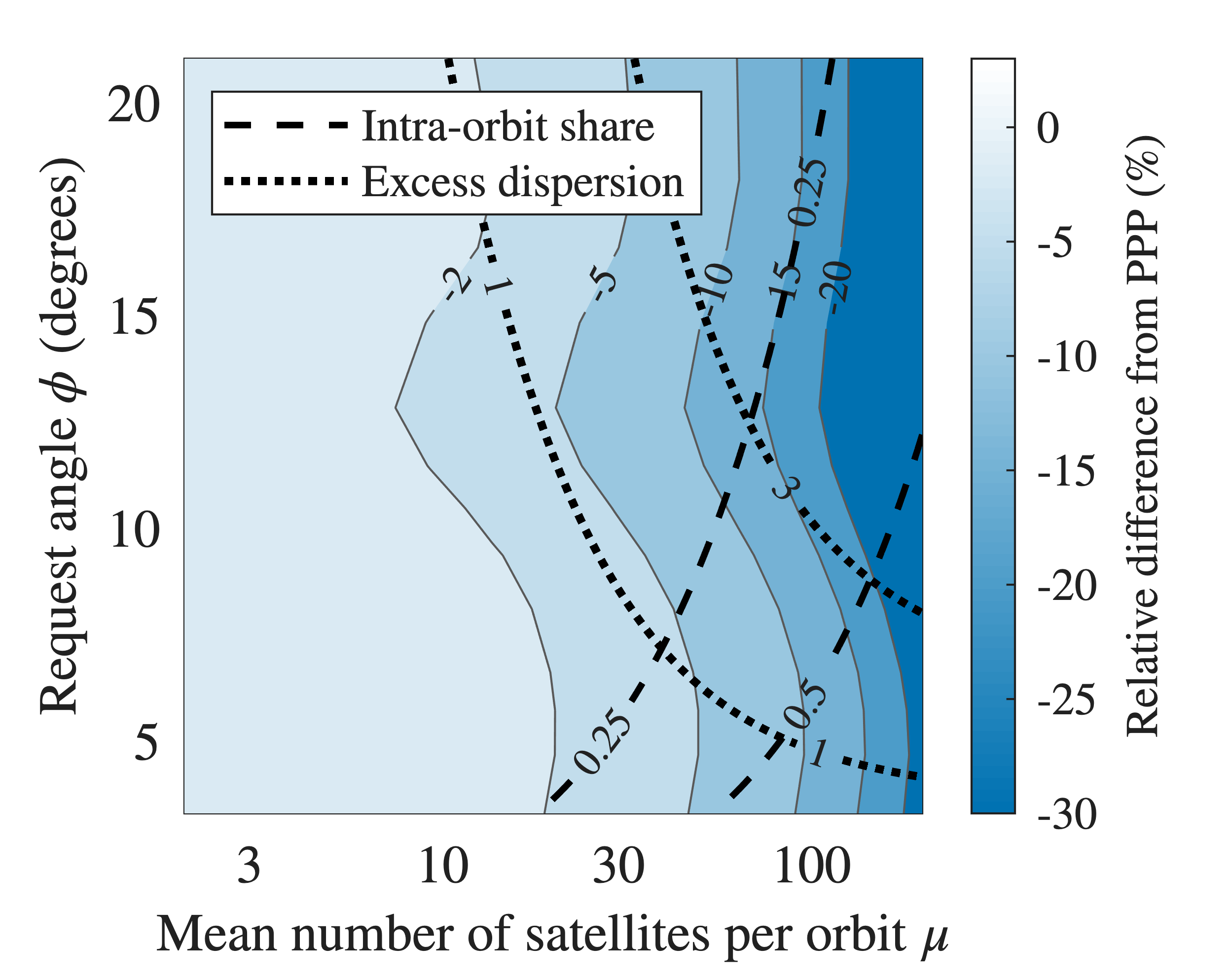}}
\caption{Orbital structure at $M=32$, $L=16$, and mean population 1200. In panels (a) and (b), lines show Theorem~\ref{thm:conditioned-coverage} for the Cox models and its PPP limit, and the BPP is shown by markers only. Panel (c) shows the difference relative to the PPP rate. Dashed and dotted lines show the indices~\eqref{eq:intra-share} and~\eqref{eq:dispersion}.}
\label{fig:geometry-benchmarks}
\end{figure*}

The remaining results return to one user per satellite. Fig.~\ref{fig:geometry-benchmarks} tests whether density alone predicts nulling performance. We compare the three Cox splits with a spherical PPP of mean population 1200 and a BPP of exactly 1200 satellites under the same protocol. Fewer, denser orbits increase nearby interference and request competition, producing different rates at equal population. Sparsely populated orbits approach the PPP and BPP results. A model that matches only the density can therefore misjudge the benefit of nulling.

The coverage curves in Fig.~\ref{fig:geometry-benchmarks}(b) cross because orbital grouping widens the interference distribution in both directions. Grouping makes an orbit with several strong interferers near the user more frequent, which lowers coverage at moderate thresholds. It also leaves the request cap empty more often, which is consistent with the higher coverage at high thresholds. At $(\lambda,\mu)=(20,60)$ and $b=10$, Theorem~\ref{thm:load} gives this probability as $G_R(0)=e^{-6.79}$, about 25 times the PPP value $e^{-b}=e^{-10}$.

To identify when an orbit-aware model is required, Fig.~\ref{fig:geometry-benchmarks}(c) maps the difference between the Cox and PPP rates over $\mu$ and $\phi$ at the same mean population. The BPP is omitted, because it stays close to the PPP at this population in Figs.~\ref{fig:geometry-benchmarks}(a) and~(b). The Cox rate is lower everywhere, and the difference grows mainly with the mean number of satellites per orbit. For $n=1200$, $M=32$, and $L=16$, the difference stays below $5\%$ at every tested request angle when $\mu$ is at most about 20. Part of the difference exists without nulling, because the serving orbit places strong interferers next to the user. The indices~\eqref{eq:intra-share} and~\eqref{eq:dispersion} locate where request competition, the remaining part of the difference, departs from the PPP. Constellations with many satellites per orbit, and activity rules that concentrate cochannel satellites on a few orbits, require an orbit-aware model.

\subsection{Robustness to the Model Assumptions}
\label{sec:num-robust}
\label{sec:num-channel}
\label{sec:displacement}
Our analysis rests on two assumptions: Rayleigh channels with perfect channel information, and scheduled users at the nadir. The first assumption sets the cost and the depth of a null, whereas the second sets who requests protection. We relax each assumption in simulations and ask whether the useful request range of Section~\ref{sec:num-design} persists.

\begin{figure*}[t]
\centering
\subfloat[Line-of-sight channels, $8\times4$ array.]{\includegraphics[width=0.32\textwidth]{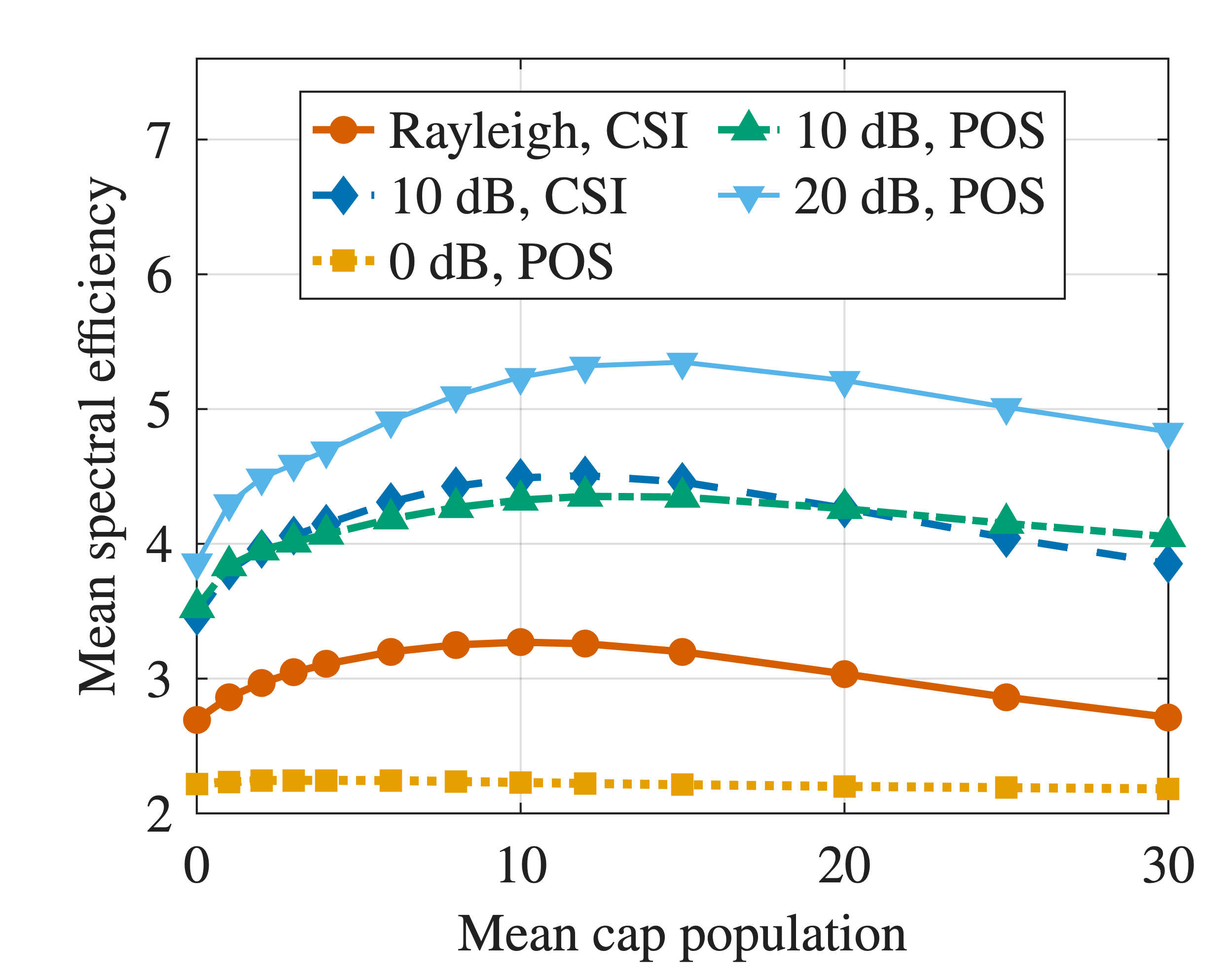}}\hfill
\subfloat[Users displaced from the nadir.]{\includegraphics[width=0.32\textwidth]{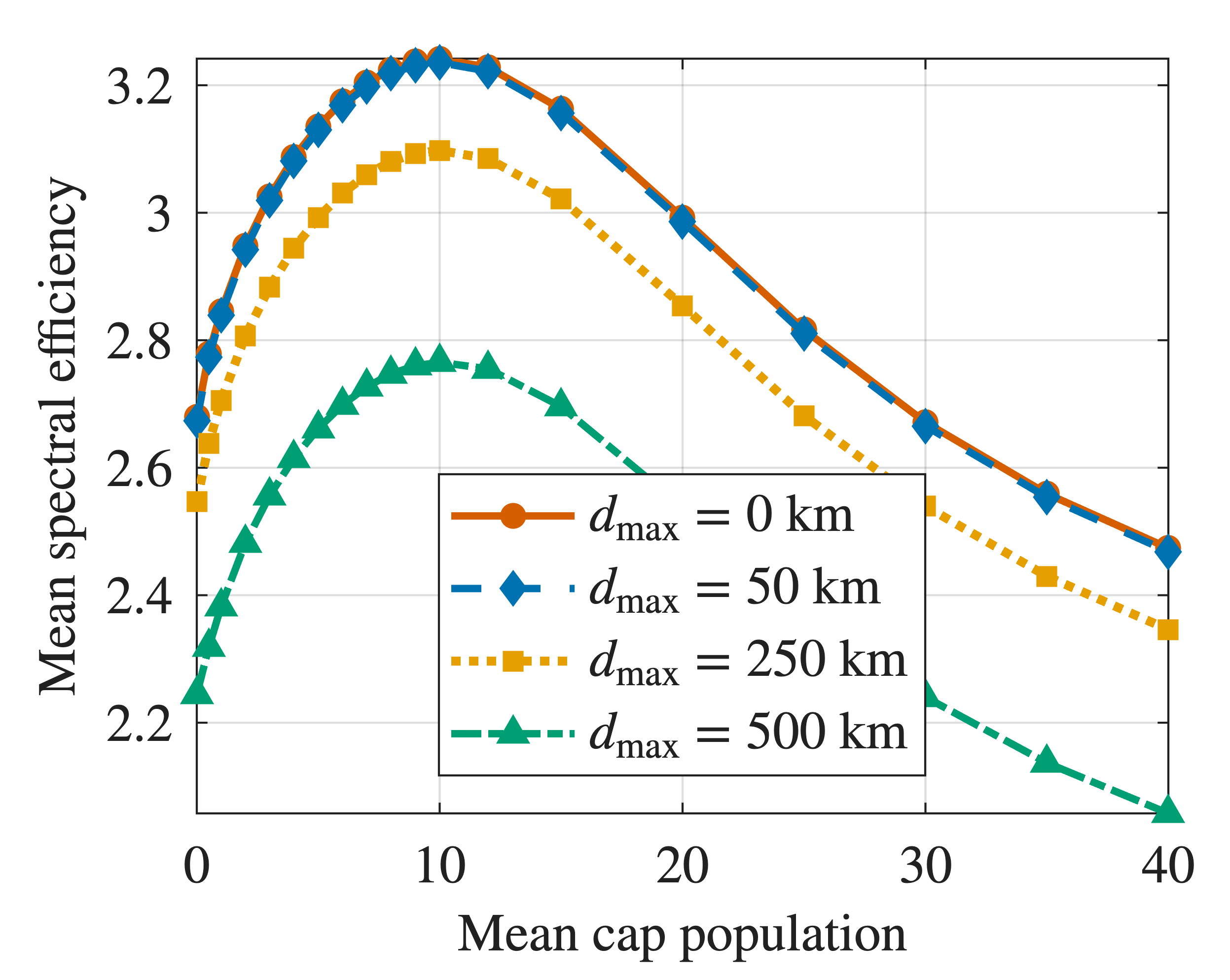}}\hfill
\subfloat[Random and nearest-first selection.]{\includegraphics[width=0.32\textwidth]{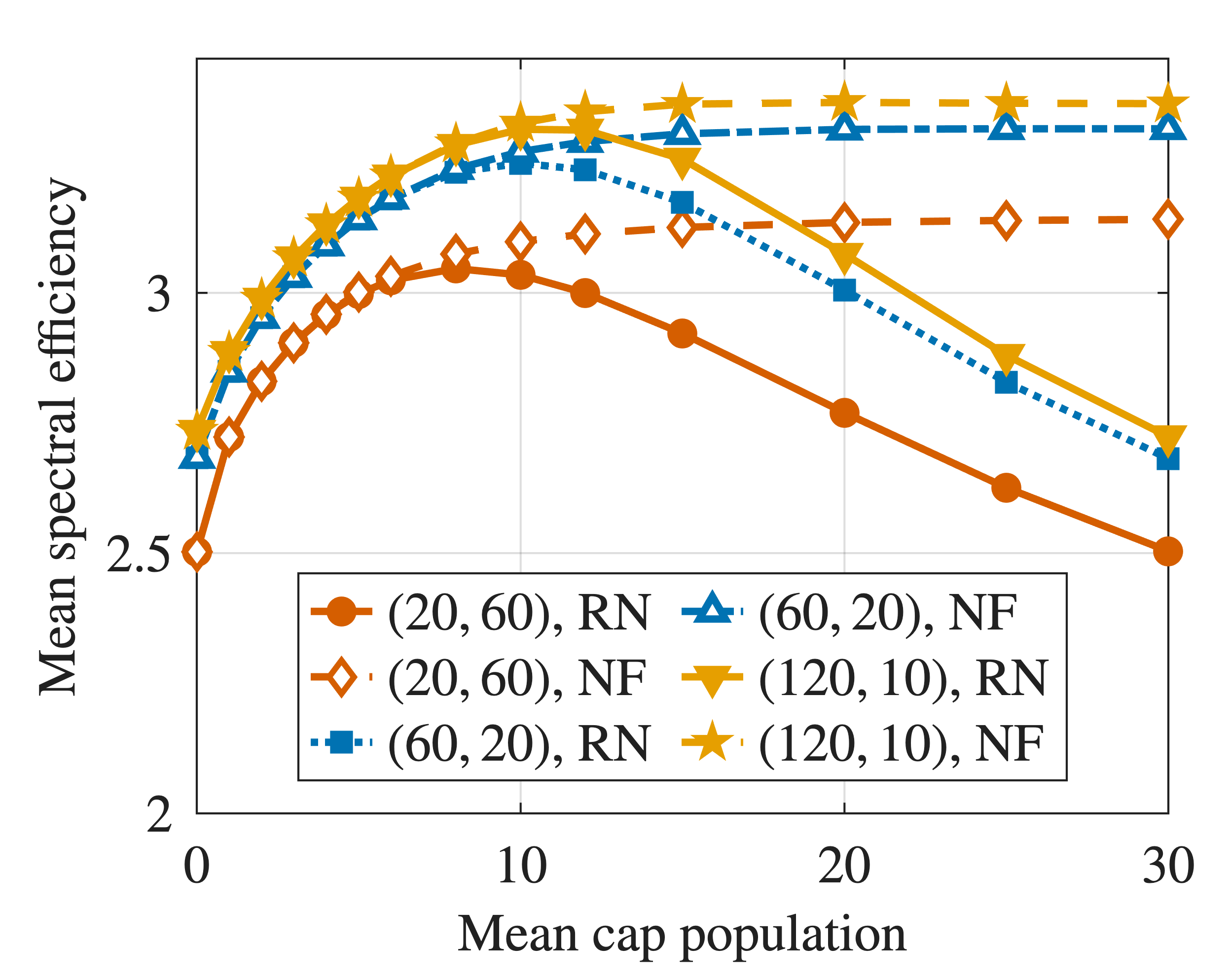}}
\caption{Mean spectral efficiency with $M=32$ and $L=16$ under relaxed assumptions and an alternative selection rule. Panels (a) and (b) use $(\lambda,\mu)=(60,20)$. In panel (a), CSI and POS denote nulls formed from the true channels and from user positions, and the dB values are the Rician factor~$K$. In panel (b), $d_{\max}$ is the displacement radius. Lines connect the markers.}
\label{fig:robust}
\end{figure*}

For the channel, each satellite carries a half-wavelength $8\times4$ planar array oriented along its velocity. We evaluate instantaneous snapshots with known satellite and user positions and array orientation. Channels follow~\eqref{eq:rician} with the steering vectors determined by the Cox geometry. We form nulls either from the true channels or from user positions as in Section~\ref{sec:channel}. In Fig.~\ref{fig:robust}(a), the useful request range persists under line-of-sight-dominated channels when nulls are formed from user positions. The peak rate of these nulls is close to that of nulls formed from the true channels. A weaker line-of-sight component reduces the peak gain and the best request angle, as the leakage $\epsilon^2$ of Section~\ref{sec:channel} predicts. At $K=0$ dB, nulling gives almost no gain. With a $4\times2$ array and $L=6$, no nulling remains preferable for every channel. These position-based nulls require no fast-fading channel information, but their gain depends on the line-of-sight component and the number of antennas.

To relax the nadir assumption, we place every scheduled user uniformly by surface area within ground radius $d_{\max}$ of its satellite's nadir. This radius represents the region over which the satellite steers its beam. Each displaced user requests nulls from other visible satellites within geocentric angle $\phi$ of its position. In these simulations, we recompute the geometry, requests, and acceptance under the Rayleigh benchmark for $d_{\max}$ up to 500 km at $(\lambda,\mu)=(60,20)$, $M=32$, and $L=16$. In Fig.~\ref{fig:robust}(b), $b=10$ remains the best tested value at every radius, although the maximum rate decreases by about $15\%$ at $d_{\max}=500$ km. In these tests, the nadir-based analysis selects the same request angle after user displacement.

The beamwidth, in contrast, sets the main-lobe footprint around the user, which is about 120 km by 250 km for the $8\times4$ array at 550 km. A null toward a requester inside this footprint costs a large part of the desired power. The explicit-array simulations of Fig.~\ref{fig:robust}(a) include this cost, which explains why the $4\times2$ array, with its wider main lobe, gains nothing from nulling.

\subsection{Validation on Starlink Constellation Data}
\label{sec:starlink-validation}
We test whether a Cox fit reproduces performance on Starlink positions under different cochannel activity rules. This test addresses the assumption of isotropic orbits with Poisson satellites, which no simulation of the Cox model can check.

We propagate the August 3, 2026 catalog~\cite{celestrak_gp} of 9497 objects in 396 orbital groups at 12 epochs over six hours using Simplified General Perturbations 4~\cite{vallado2006sgp4}. Without resource-assignment data, we compare independent satellite activity with probability $1200/9497$ against whole-plane activity, which activates all satellites on uniformly selected orbits. Randomizing the number of active groups gives both rules mean active population 1200. We use alternate epochs for fitting and for evaluation.

We obtain a Cox fit in each absolute latitude band ($5^\circ$--$15^\circ$, $20^\circ$--$30^\circ$, and $40^\circ$--$50^\circ$). We match altitude to mean nadir path gain $h^{-\alpha}$. For the mean-matched fit, we choose $\lambda,\mu$ to match the Palm mean numbers of visible orbits and visible interferers, $1+\lambda\sin\phi_v$ and $\lambda\mu(1-\cos\phi_v)/2+\mu\phi_v/\pi$. The number of visible orbits counts the orbital groups whose great circles intersect the visible cap of the user, including the serving group. Under whole-plane activity, it counts only active groups. Independent activity yields more than 350 orbits with about three satellites each, whereas whole-plane activity yields fewer than 60 orbits with about 25 satellites each.

In addition, we fit the Cox model to the mean and variance of the request load (the mean- and variance-matched fit). Theorem~\ref{thm:load} gives the mean and variance of the load. At one request angle, the load mean and variance give candidate pairs $(\lambda,\mu)$. With $\eta=(1-\cos\phi)/2$ and $\kappa=\pi^{-2}\int_0^\phi\omega_\phi(t)^2\cos t\dd t$, a load mean $m$ and variance $v$ require
\begin{equation}
 \frac{\phi}{\pi}\mu^2-m\mu+\frac{(v-m)\eta}{\kappa}=0,\qquad
 \lambda=\frac{m-\mu\phi/\pi}{\eta\mu}.
 \label{eq:variance-fit}
\end{equation}
Starting from each positive root of~\eqref{eq:variance-fit}, we fit the measured load means and variances at five request angles jointly by minimizing their relative squared errors, and we keep the fit with the smaller error.

\begin{figure*}[t]
\centering
\subfloat[Independent satellite activity.]{\includegraphics[width=0.32\textwidth]{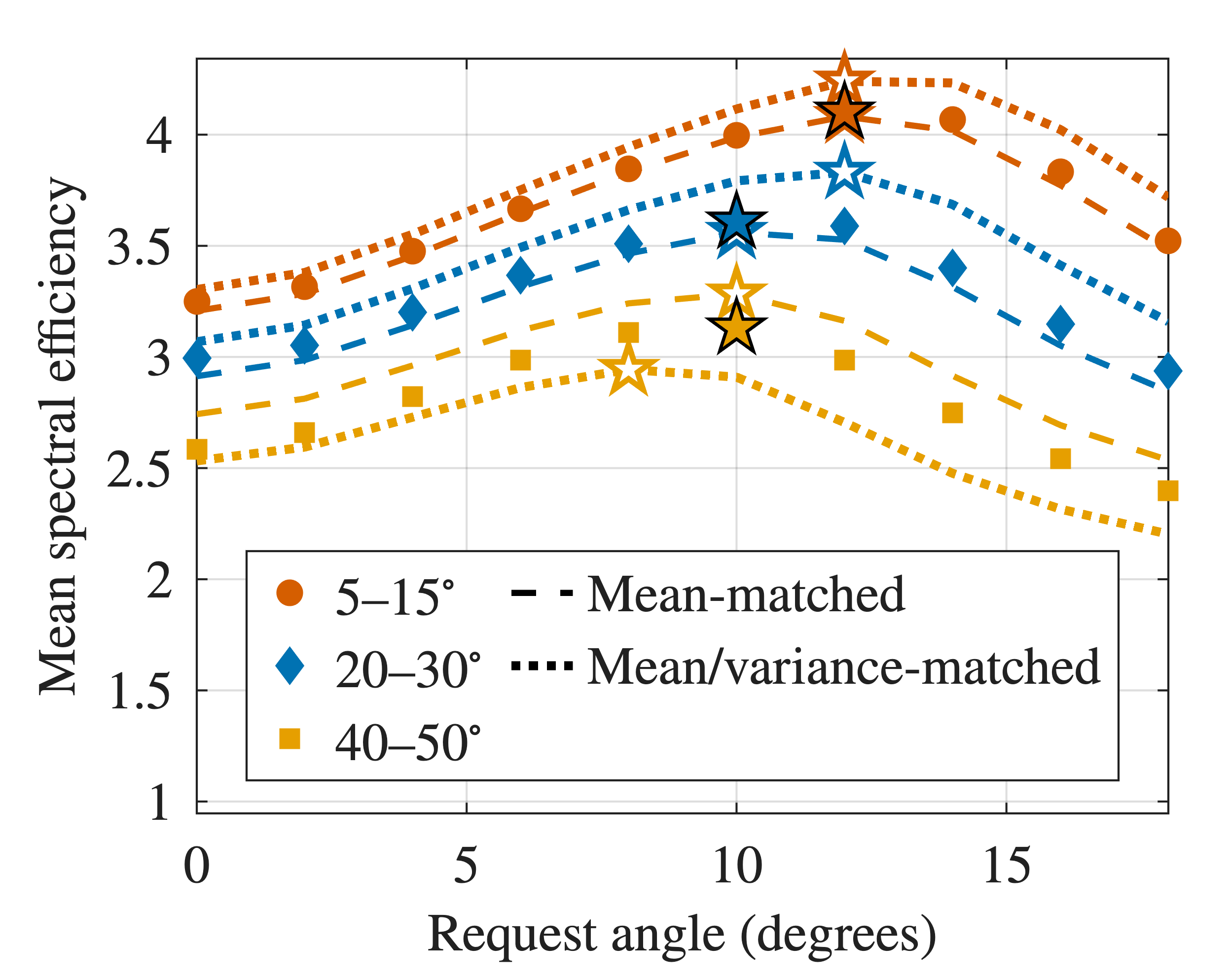}}\hfill
\subfloat[Whole-plane activity.]{\includegraphics[width=0.32\textwidth]{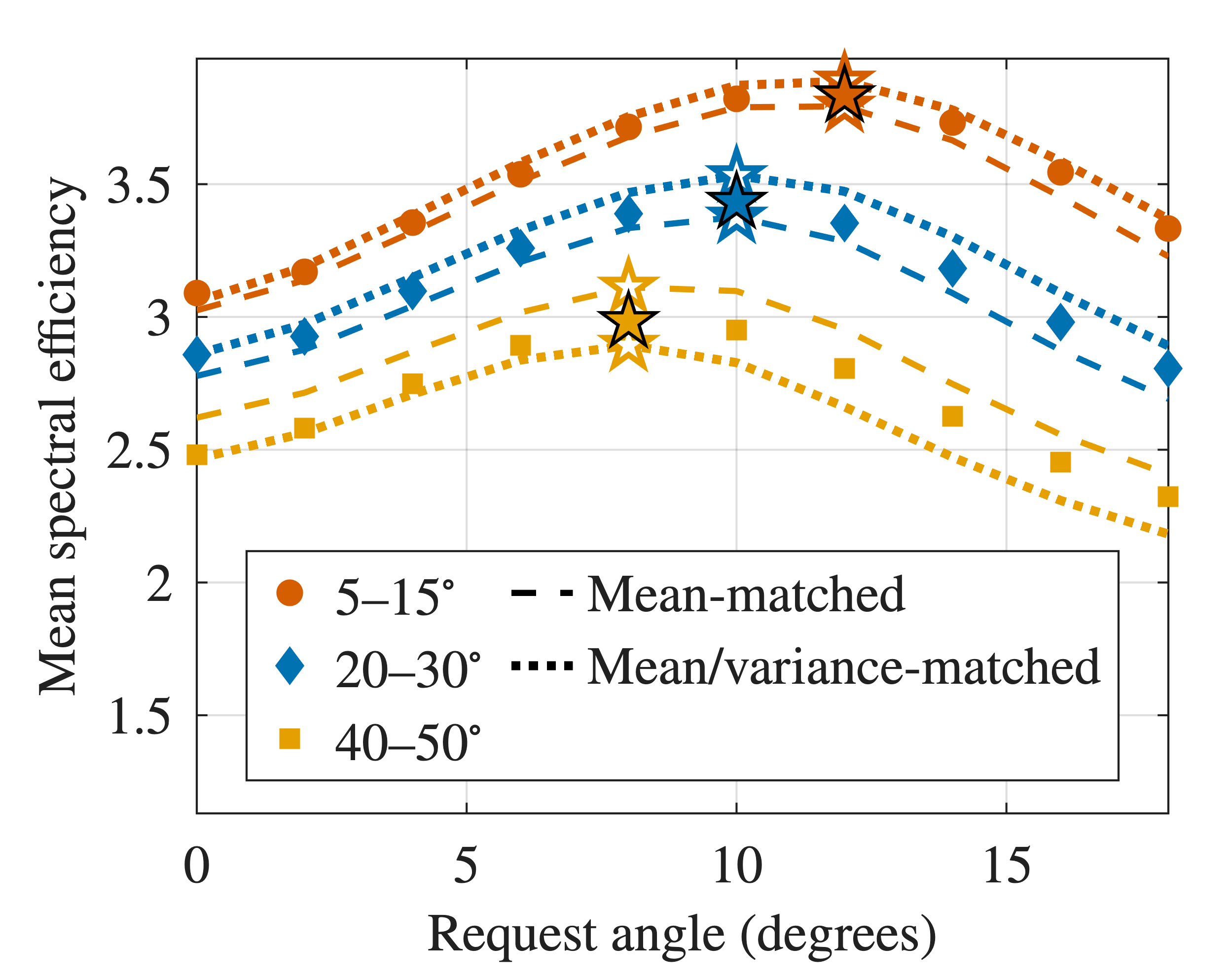}}\hfill
\subfloat[Satellites around the user, Starlink over Cox.]{\includegraphics[width=0.32\textwidth]{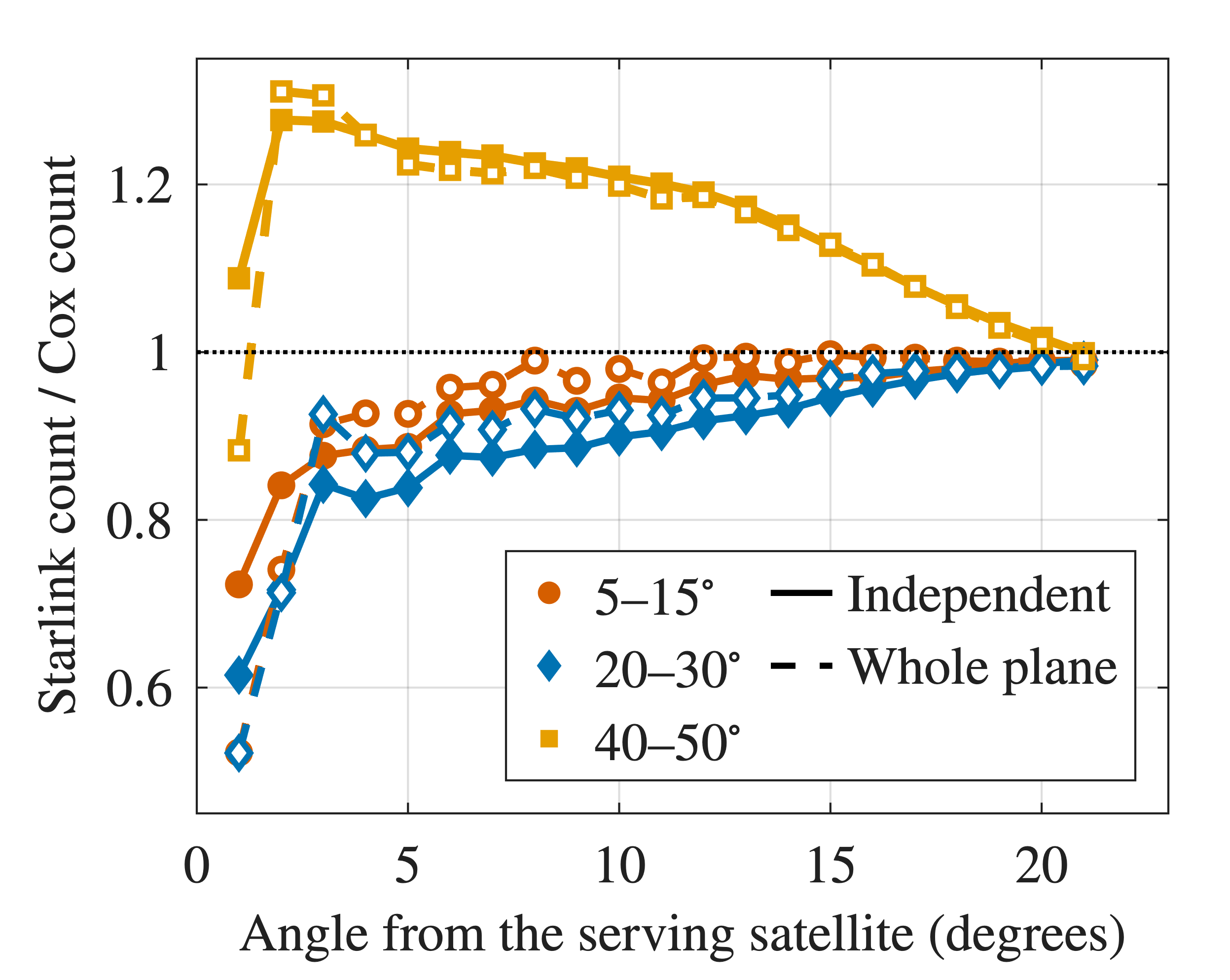}}
\caption{Starlink comparison with $M=32$ and $L=16$ on test epochs. In panels (a) and (b), markers show simulations on Starlink positions. Dashed and dotted lines show the serving-load-conditioned rate approximation for the mean-matched (visible counts) and mean- and variance-matched (request load) Cox fits. Filled and open stars mark the largest Starlink and Cox rates, respectively. Panel (c) divides the number of active satellites within angle $\theta$ of the serving satellite on Starlink positions by the same number under the mean-matched fit. Solid and dashed lines show independent and whole-plane activity.}
\label{fig:starlink-validation}
\end{figure*}

The Cox curves reproduce the rise and subsequent decline in spectral efficiency in Figs.~\ref{fig:starlink-validation}(a) and~(b). The stars show that the best request angle of each Cox fit lies within one $2^\circ$ grid step of that of Starlink. Additional simulations of the mean-matched Cox fits agree closely with the formula and select the same best request angle on the tested grid. We next examine the fitted geometry to investigate the remaining discrepancy.

Whole-plane activity lowers the rate on the same positions. At $\phi=10^\circ$ in the highest-latitude band, it increases the mean intra-orbit load from $0.30$ to $2.36$. Resource assignment therefore changes orbital grouping and request competition at unchanged positions and mean active population.

In the highest-latitude band, the mean-matched Cox fit underestimates the load variance under both activity rules, and its rate deviates most from the Starlink rate. To locate the source of this error, Fig.~\ref{fig:starlink-validation}(c) compares the number of active satellites around the serving satellite with that of the mean-matched fit. In the band of $40^\circ$ to $50^\circ$, the Starlink count exceeds the mean-matched Cox count by $20\%$ to $30\%$ for angles between $2^\circ$ and $10^\circ$. The ratio decreases to one at the edge of the visible cap, where the mean-matched fit matches the count by construction. In the two lower bands, the ratio stays below one, so the excess near the user is specific to the highest-latitude band.

This excess is consistent with the latitude dependence of the satellite density. This band contains the highest latitudes of the $43^\circ$ shell and lies just below those of the $53^\circ$ shell. The satellites of a shell with inclination $i$ have a surface density proportional to $(\sin^2 i-\sin^2\gamma)^{-1/2}$ at latitude $\gamma$, which grows steeply toward $\gamma=i$. Scheduled users lie at the nadir of active satellites, so the users of this band concentrate where this density is largest. The satellite density is high near these serving satellites. At larger angular separations, the count ratio in Fig.~\ref{fig:starlink-validation}(c) decreases toward one.

The two Cox fits reproduce different parts of the satellite population profile in the highest-latitude band. The mean-matched fit matches visible counts but underestimates the number of satellites within the request cap. Its users issue fewer requests and lose fewer antenna dimensions, so it predicts a higher rate. The mean- and variance-matched fit matches the load mean and variance but leaves more unprotected interferers elsewhere in the visible cap, so it predicts a lower rate. The Starlink rates lie between the two fits. Matching the load mean and variance does not improve rate prediction in this band. Near the highest latitudes of a shell, rate prediction would benefit from a latitude-dependent orbit density. Nevertheless, both Cox fits select request angles within one $2^\circ$ grid step of the Starlink simulation optima in all three bands. The orbit-aware analysis therefore guides request-angle selection for these Starlink configurations.

\subsection{Alternative Selection Rule and Frequency Reuse}
\label{sec:num-policy}
The protocol accepts requests at random and reuses the full band. We compare random and nearest-first request selection. We also compare full-band nulling with nulling combined with frequency reuse.

Nearest-first selection removes the rate loss of wide caps in Fig.~\ref{fig:robust}(c), because random selection spends nulls on distant requesters. Its rate no longer decreases beyond the best request angle of random selection, so the request angle needs less tuning. Its advantage at the best request angle is largest for densely populated orbits, where competition for nulls is strongest.

Under random reuse with $K_{\rm f}$ sub-bands, each satellite transmits its full power in one sub-band chosen uniformly at random, so the normalized noise becomes $\nu/K_{\rm f}$. The cochannel satellites of one sub-band then form a Cox process with $(\lambda,\mu/K_{\rm f})$, so all preceding results apply. Per unit of the total band at $(\lambda,\mu)=(60,20)$, $M=32$, and $L=16$, nulling within the full band reaches $3.25$ bit/s/Hz at $b=10$, whereas reuse with two and three sub-bands, each combined with nulling, reaches at most $2.54$ and $2.17$ bit/s/Hz over the tested request angles. Reuse reduces interference and competition but divides the band. Nulling keeps the band and removes the strongest interference at the cost of antenna dimensions. Unlike joint transmission, it requires neither data sharing nor phase synchronization.

\section{Conclusion}
\label{sec:conclusion}
We analyzed interference nulling with finite antenna resources in a spherical Cox network. The joint request distributions retain shared orbital structure and connect desired-signal loss at the serving satellite to the protection obtained from interferers. At equal mean satellite population and antenna budget, fewer, denser orbits create stronger nearby interference and greater competition for nulls. A greater need for suppression can therefore coexist with a lower probability of obtaining protection. With few antennas, desired-signal loss can make no nulling preferable. With more antennas, a moderate request cap can improve spectral efficiency. Request-angle and null-budget choices should therefore account for both antenna resources and the number of cochannel satellites per orbit. The mean-power criterion selects the request angle from the antenna resources, null budget, and orbital parameters without a coverage computation.

Future work should model a latitude-dependent orbit density fitted to the inclinations of Starlink shells. Including channel acquisition and control routing would connect the current spatial-resource accounting to time--frequency costs.

\appendices
\section{Proof of Theorem~\ref{thm:coverage}}
\label{app:coverage}
Let $Y=\widetilde I+\nu$. Under the approximation in Section~\ref{sec:approx}, the marks of the visible satellites $x\neq x_0$ are independent conditional on the geometry. The acceptance indicator $B_x$ has mean $q_c(\theta_x)$, where $c$ is the orbital type of $x$, and $q_c(\theta)=0$ outside the request cap as extended in Section~\ref{sec:angle-rule}. The unaccepted gain $H_x$ is exponential with unit mean. By reciprocity, $R_0=\sum_x\ind\{\theta_x\leq\phi\}$ counts the satellites within the request cap of $x_0$, and $\widetilde I=\sum_x(1-B_x)H_x\ell(\theta_x)$. Both sums range over the visible satellites because $\phi\leq\phi_v$. Hence $z^{R_0}e^{-s\widetilde I}$ is a product of one factor per visible satellite. Since $\E[e^{-sH_x\ell(\theta)}]=1/(1+s\ell(\theta))$, averaging this factor over the marks gives $F_c(z,s,\theta_x)$ in~\eqref{eq:F-link}. For $|z|\leq1$ and $s\geq0$, every factor satisfies $|F_c|\leq1$, so the probability generating functionals below apply.

We condition on the orbits in Lemma~\ref{lem:palm}. On the serving orbit, a satellite at arc distance $\theta$ from $x_0$ has separation $\theta$, and the visible part consists of two arcs of length $\phi_v$ on either side of $x_0$. Its satellites form a Poisson process along the orbit with intensity $\mu/(2\pi)$ per radian of arc. Its probability generating functional over these two arcs gives the factor $\mu/\pi$ and $V_{\ii}$ in~\eqref{eq:V-in}.

On an ordinary orbit at offset $t$, let $\xi$ be the arc position of a satellite measured from the point of the orbit nearest to $x_0$. The right spherical triangle with legs $t$ and $\xi$ gives the separation $\theta(t,\xi)=\arccos(\cos t\cos\xi)$. The satellite is visible when $\theta(t,\xi)\leq\phi_v$, that is, when $|\xi|\leq\omega_v(t)$. The same generating functional over the two arcs $|\xi|\leq\omega_v(t)$ gives $V_{\ee}$ in~\eqref{eq:V-out}.

Conditional on the orbits, the satellite processes on different orbits are independent. The conditional expectation is therefore $V_{\ii}$ times one factor $V_{\ee}(z,s,t)$ per ordinary orbit, where $|V_{\ee}|\leq1$ and $V_{\ee}=1$ for $t>\phi_v$. The offsets of the ordinary orbits form a Poisson process with intensity $\lambda\cos t\dd t$ (Section~\ref{sec:load}), so its probability generating functional gives the outer exponential in~\eqref{eq:joint-transform}. Since the serving orbit is independent of the other orbits by Lemma~\ref{lem:palm}, multiplying by $V_{\ii}$ and by the noise factor $e^{-s\nu}$ proves~\eqref{eq:joint-transform}. In particular, $F_c(z,0,\theta)=z^{\ind\{\theta\leq\phi\}}$ gives $\mathcal J(z,0)=G_R(z)$ and $\mathcal J(1,0)=1$.

Conditional on the geometry, the desired power is $\GammaDist(M-\min(L,R_0),1)$ by Lemma~\ref{lem:beam}. It is independent of $\widetilde I$, because the interference gains at $u_0$ come from the beams of other transmitters. For an integer shape $d$, the Gamma survival function gives $\PP(G_0>\tau Y\mid d,Y)=\sum_{j=0}^{d-1}e^{-\tau Y}(\tau Y)^j/j!$. The $j$th derivative of $\E[e^{-sY}]$ is $\E[(-Y)^je^{-sY}]$, so the expectation of each term equals $T_j\E[e^{-sY}]$ at $s=\tau$. Since the desired shape is at least $M-L$, the first $M-L$ terms occur for every load and give the first sum in~\eqref{eq:coverage-joint}, with $\Eo[e^{-sY}]=\mathcal J(1,s)$.

When $R_0=r<L$, the desired shape is $M-r$, and the $L-r$ additional terms $j=M-L,\ldots,M-r-1$ are averaged only on the event $\{R_0=r\}$. For $|z|\leq1$, the transform~\eqref{eq:joint-transform} expands as $\mathcal J(z,s)=\sum_{r\geq0}z^r\Eo[\ind\{R_0=r\}e^{-sY}]$. We extract the coefficient of $z^r$ to obtain
\begin{equation}
 J_r(s)=\Eo[\ind\{R_0=r\}e^{-sY}].
 \label{eq:Jr-event}
\end{equation}
Applying $T_j$ to $J_r$ and summing over $j=M-L,\ldots,M-r-1$ and $r=0,\ldots,L-1$ gives the second sum.

Differentiation under the expectation is valid for $s>0$, because $y^je^{-sy}\leq(j/(es))^j$ for $y\geq0$. At $\tau=0$, every term with $j\geq1$ vanishes, including the whole second sum since $j\geq M-L\geq1$. This uses the finite power moments of $Y$, which exist because $\ell\leq1$ gives $\widetilde I\leq\sum_xH_x$ over the visible satellites, whose number has finite moments. The continuous limit is therefore $T_0\mathcal J(1,0)=1$, which completes the proof.

\section{Proof of Theorem~\ref{thm:conditioned-coverage}}
\label{app:conditioned}
We fix a class $B_k$. We then consider an auxiliary model with the same Palm distribution of the geometry, in which every visible interferer of orbital type $c$ at separation $\theta$ carries an independent acceptance mark with mean $q_{c,B_k}(\theta)$, whatever the serving load. Its link factors depend only on satellite position and orbital type, as in Theorem~\ref{thm:coverage}. The argument of Appendix~\ref{app:coverage} therefore applies with $q_c$ replaced by $q_{c,B_k}$. It gives $\mathcal J_k(z,s)$ as the joint transform of $R_0$ and of the interference plus noise in this auxiliary model.

On a constellation with $R_0\in B_k$, the conditional approximation assigns exactly the acceptance probabilities $q_{c,B_k}$. On the event $\{R_0\in B_k\}$, the auxiliary model and the conditional approximation therefore give the geometry and the acceptance marks the same joint distribution. As in~\eqref{eq:Jr-event}, the coefficient of $z^r$ in $\mathcal J_k$ is the expectation on the event $\{R_0=r\}$. Applying $\mathcal P_{B_k}$ sums these coefficients over $r\in B_k$, which selects precisely the configurations with $R_0\in B_k$. Hence, $\mathcal P_{B_k}\mathcal J_k(z,s)=\Eo[\ind\{R_0\in B_k\}e^{-s(I_{\rm cond}+\nu)}]$, the unnormalized expectation of $e^{-s(I_{\rm cond}+\nu)}$ on that event.

On this event, the desired Gamma shape is the constant $d_k$, and the desired power is conditionally independent of $I_{\rm cond}$. Its survival expansion has the $d_k$ terms $j=0,\ldots,d_k-1$. As in Appendix~\ref{app:coverage}, applying $T_j$ to the unnormalized transform averages each term on the event, which gives the inner sum in~\eqref{eq:conditioned-coverage}. Since the load classes are disjoint and exhaustive, we sum over $k$ to obtain the coverage probability.

The final class $B_{k_{\max}}=\{r_*,r_*+1,\ldots\}$ contains infinitely many loads. The coefficients of $\mathcal J_{k_{\max}}(z,s)$ are nonnegative and sum to $\mathcal J_{k_{\max}}(1,s)\leq1$, so evaluating its power series at $z=1$ sums all of them. Subtracting the finitely many coefficients with $r<r_*$ leaves the sum over $B_{k_{\max}}$ in~\eqref{eq:class-tail}, which completes the proof.

\end{document}